\documentclass[twocolumn,
 aps,
]{revtex4-2}
\usepackage{appendix} 
\usepackage{graphicx}
\usepackage{amsmath}
\usepackage{amssymb}
\usepackage{amsfonts}
\usepackage{array}[=2016-10-06]
\usepackage{dcolumn}
\usepackage{bm}
\begin{document}
\title{Equilibria of orbiting charged fluids: From kinematic to canonical Pfaffian representations of the relativistic Euler equations}

\author{Ji\v{r}\'{i} Kov\'{a}\v{r}}
  \email{jiri.kovar@physics.slu.cz}
\author{Petr Slan\'{y}}
\author{Claudio Cremaschini}
\affiliation{Research Centre for Theoretical Physics and Astrophysics, 
	Institute of Physics, Silesian University in Opava, 
	Bezru\v{c}ovo n\'{a}m. 1150/13, CZ-746 01 Opava, Czech Republic}

\author{Vladim\'{i}r Karas}
\affiliation{Astronomical Institute of the Czech Academy of Sciences,\\
Bo\v{c}n\'{i} II 1401, CZ-141\,31\,Prague, Czech Republic}

\date{\today}
\begin{abstract}
We study stationary equilibria of charged perfect fluids in
circular motion in general stationary, axisymmetric, circular
spacetimes with stationary and axisymmetric electromagnetic
fields. Our general analysis neglects fluid self-gravity but
retains the electromagnetic self-field and the full relativistic
specific enthalpy.
We first express the relativistic Euler equations in Pfaffian form.
In the kinematic representation, we obtain an exact first
integral for constant angular velocity and constant specific
charge even when both the temporal and azimuthal components
of the electromagnetic four-potential contribute.
We then develop a canonical representation and systematically
study analytical integrability in both representations, deriving
first integrals for several classes of rotational and specific
charge profiles. Incorporating both potential components into
the canonical momenta reduces the number of differential terms
from four to three and avoids separate integration of the
electromagnetic terms. This could facilitate self-consistent
calculations of the self-field via the Euler--Maxwell equations.
The main advantage arises for a prescribed constant specific
charge. Its differential vanishes and the Euler equations
in canonical variables have the same formal structure as
in the neutral-fluid case. Suitable canonical rotation laws then
yield exact first integrals even for differential rotation.
We illustrate this case for a fluid with constant canonical
specific angular momentum orbiting a Schwarzschild black hole
in an asymptotically uniform magnetic test field. As the specific
charge tends to zero, we continuously recover the critical
neutral torus with constant kinematic specific angular momentum.
The two representations are equivalent, yet their
sufficient integrability conditions involve different profile
choices and yield only partially overlapping classes of solutions.
\end{abstract}

\maketitle

\section{Introduction}
\label{Introduction}
The study of fluid equilibria in strong gravitational 
fields represents an important problem in relativistic astrophysics.
Of particular interest are geometrically thick accretion disks, which can
be modeled as equilibrium toroidal fluid configurations (tori) orbiting
black holes and other compact gravitating bodies
\cite{Fra-Kin-Rai:2002:AccretionPower:,Abr-Fra:2013:LRR:}. The existence
and structure of these tori may be influenced not only by the gravitational
field of the central body but also by electromagnetic fields associated
with it, large-scale ambient electromagnetic fields, and, in more general
models, fields generated by the fluid itself.

Early analytical models of geometrically thick accretion disks and related
equilibrium tori in Schwarzschild and Kerr spacetimes were developed
within the framework of neutral, nonmagnetized perfect-fluid hydrodynamics~\cite{Fis-Mon:1976:ApJ:,Koz-Jar-Abr:1978:AA:,Abr-Jar-Sik:1978:AA:}.
In these models, equilibrium is governed by the balance between
gravitational, centrifugal, and pressure-gradient forces. For suitable
rotation laws, the relativistic Euler equations admit well-known first
integrals, allowing the construction of equilibrium tori, including
critical configurations with a cusp through which fluid may overflow.
These early models have also provided a basis for subsequent studies of
equilibrium tori in other spacetimes, including Schwarzschild--de Sitter~
\cite{Stu-Sla-Hle:2000:AA:,Stu-Sla-Kov:2009:CQG:}, Kerr--de Sitter~
\cite{Sla-Stu:2005:CQG:}, and Reissner--Nordstr\"om--(anti-)de Sitter~\cite{Kuc-Sla-Stu:2011:JCAP:} spacetimes. More recently, neutral fluid
tori have been studied in parametrized spherically symmetric black-hole
spacetimes~\cite{Cas-Rez:2023:MNRAS:}, in the gravitational fields of
Reissner--Nordstr\"om black holes and naked singularities
\cite{Mis-Kra-Klu:2024:PRD:}, and around rotating neutron stars in the
Hartle--Thorne geometry~\cite{Mat-etal:2024:AA:}. These neutron-star
torus models have also been used to study the precession of the inner
accretion flow~\cite{Tor-etal:2025:AA:}.

In astrophysical environments, however, accreting fluids may contain
ionized components whose dynamics can be strongly influenced by
electromagnetic fields, including those generated by electric currents
within the fluid. A widely used theoretical framework for magnetized
fluids in strong gravitational fields is general relativistic
magnetohydrodynamics (GRMHD). In particular, astrophysical fluids are frequently modeled as quasineutral plasmas in the
ideal-MHD limit, which assumes infinite electrical conductivity and
a vanishing electric field in the comoving frame~\cite{Fon:2008:LRR:}.
This approximation is widely employed in
numerical simulations of accretion disks and flows and their associated
electromagnetic phenomena~\cite{Gam-McK-Tot:2003:ApJ:,Yua-Nar:2014:ARAA:,Dhr-etal:2025:ApJS:}.
Within the same ideal-MHD framework, hydrodynamic torus models have
also been extended to include a toroidal magnetic field, yielding
analytical equilibrium solutions in Kerr spacetime~\cite{Kom:2006:MNRAS:}.
The assumption of infinite electrical conductivity can, however, be
relaxed within resistive GRMHD, which accounts for the finite
conductivity of the plasma~\cite{Buc-Del:2013:MNRAS:} and has been
used, for example, to study magnetic diffusion in accretion disks
around black holes~\cite{Qia-etal:2017:ApJ:}.
Thus, although the plasmas modeled as fluids in GRMHD are typically
quasineutral, electromagnetic interactions play an essential role
in their dynamics.

A complementary approach is to consider the limit opposite to that
of ideal MHD, namely vanishing effective conductivity in Ohm's law.
In this limit, we can allow a
nonzero macroscopic electric charge density and model the fluid as a
single effective charged component. The charge is then advected with
the fluid, so that the electric current is purely convective. This
charged-fluid model was introduced in a relativistic setting~\cite{Kov-etal:2011:PRD:}, and its Newtonian counterpart was
subsequently developed~\cite{Sla-etal:2013:ApJS:}. In this
description, the electric field measured in the comoving frame need not
vanish. Although this model represents a different idealization of
astrophysical fluids, it provides a useful theoretical framework for
investigating how the Lorentz force modifies relativistic fluid
equilibria, the locations of their centers, and the topology of their
equipotential surfaces, as shown for particular
choices of the spacetime metric and background electromagnetic
field~\cite{Kov-etal:2014:PRD:,Kov-etal:2016:PRD:,Tro-etal:2018:PRD:,Sch-etal:2018:PRD:,Tro-etal:2020:PRD:,Kov-etal:2020:CQG:,Stu-etal:2022:PRD:,Tro:2024:IJMPD:}. For suitable field configurations, this model also admits equilibrium
structures outside the equatorial plane, including levitating
tori~\cite{Kov-etal:2016:PRD:} and polar
clouds~\cite{Kov-etal:2014:PRD:,Sch-etal:2018:PRD:}.

The present work directly continues and generalizes our previous
studies of charged-fluid equilibria in strong gravitational
and electromagnetic fields~\cite{Kov-etal:2011:PRD:,
Kov-etal:2014:PRD:,Kov-etal:2016:PRD:,Tro-etal:2020:PRD:,
Stu-etal:2022:PRD:}.
We adopt the same charged-fluid model and summarize
its assumptions in Sec.~\ref{Background and fluid}.
More specifically, we study stationary
and axisymmetric configurations of a charged perfect fluid in purely
circular motion in circular spacetimes, neglecting the fluid's
self-gravity but retaining the contribution of its electromagnetic
self-field in both the general equations and the results derived from
them. The gravitational and electromagnetic fields are described through the spacetime metric and electromagnetic four-potential, without restricting them to particular forms beyond the assumed stationarity, axisymmetry, and spacetime circularity. Assuming a barotropic equation of state and a uniform specific entropy throughout the fluid, we retain the full relativistic
specific enthalpy and seek the corresponding enthalpy potential
distribution as a solution of the relativistic Euler equations. The rotational profile, specified in terms of the kinematic specific angular momentum, and the specific charge profile are treated as ansatz profiles.

However, these ansatz profiles cannot, in general, be prescribed
arbitrarily because they must satisfy the integrability condition of
the relativistic Euler equations, as illustrated by earlier
studies~\cite{Kov-etal:2014:PRD:,Kov-etal:2016:PRD:,Tro-etal:2018:PRD:,Sch-etal:2018:PRD:,Tro-etal:2020:PRD:,Kov-etal:2020:CQG:,Stu-etal:2022:PRD:,Tro:2024:IJMPD:}. This condition couples the rotational and specific charge profiles through the electromagnetic four-potential components and the prescribed spacetime metric, and may also involve the unknown enthalpy potential
itself. A central mathematical difficulty in constructing charged-fluid equilibria is therefore not only to solve the Euler equations for the enthalpy potential, but also to determine the classes of rotational and specific charge
profiles satisfying the integrability condition. In principle, this coupled problem
can be addressed numerically. 
Our aim here, however, is to identify conditions under which the Euler
equations admit analytical first integrals and to derive these integrals
even in cases where they determine the enthalpy potential only implicitly.
For this purpose, we express the Euler equations in Pfaffian form
and examine two representations, one in terms of kinematic variables
and the temporal and azimuthal components of the electromagnetic
four-potential, and the other in terms of canonical momenta and the
specific charge. 
In each representation, a suitable choice of functional dependencies
for the coefficients multiplying the differentials can provide
sufficient conditions for analytical integration by allowing individual
terms in the Pfaffian form to be integrated separately. This choice
in turn restricts the rotational and specific charge profiles that can
be prescribed.

In Sec.~\ref{Kinematic}, we first revisit the
kinematic Pfaffian representation used in our previous work~\cite{Kov-etal:2020:CQG:} to construct particular classes
of charged-fluid equilibria.
Its four differential terms involve
the covariant temporal component of the fluid
four-velocity, the kinematic specific angular momentum,
and the temporal and
azimuthal components of the electromagnetic
four-potential.
When only one electromagnetic four-potential component contributes,
a suitable choice of functional dependencies for the coefficients
multiplying the differentials allows the kinematic rotational profile
to be specified a priori, with the corresponding specific charge
profile determined a posteriori.
When both components contribute, however, choosing compatible functional
dependencies for the coefficients and carrying out the subsequent
integration can be more involved, even for relatively simple
electromagnetic fields. Moreover, even when only one electromagnetic
four-potential component contributes, constructing
explicit equilibria with a prescribed constant
specific charge may remain difficult for
general kinematic rotation laws.

An instructive example is our earlier construction of a differentially
rotating fluid in Schwarzschild spacetime with an asymptotically uniform
magnetic field~\cite{Kov-etal:2020:CQG:}. For the particular kinematic
rotation law prescribed there, the resulting specific charge profile
approaches a constant in the cold-fluid limit. 
In the neutral limit, however, the solution does not
exhibit a local maximum of the specific enthalpy
surrounded by closed equipotential surfaces, as required
for an equilibrium torus.
More generally, the existence of an
analytical first integral does not
by itself guarantee a physically
admissible equilibrium torus, since
its existence also depends on the
geometry of the level surfaces of the
resulting enthalpy potential.
Although the cold-fluid approximation
is not generally required by the
kinematic representation, these limitations
motivate a more systematic examination of
integrability in the kinematic representation
and the development of an alternative
representation.

In the present work, we therefore systematically examine
sufficient conditions for analytical integration in the
kinematic representation, an aspect that was beyond the
scope of our previous studies. In particular, we show that
for rigid rotation an exact first integral can be obtained
for a prescribed constant specific charge even when both
electromagnetic four-potential components contribute.

Following this analysis, we develop a canonical Pfaffian representation
of the Euler equations in terms of canonical momenta and the
specific charge in Sec.~\ref{Canonical Pfaffian}.
In this representation, both electromagnetic
four-potential components enter the canonical
momenta, while the remaining explicit
electromagnetic contribution is proportional
to the differential of the specific charge.
The resulting Pfaffian equation contains
three differential terms on its right-hand side rather than
four.
This structure is particularly advantageous when a constant specific
charge is prescribed a priori, since its differential vanishes and
the Euler equations acquire the same formal structure in canonical
variables as in the neutral-fluid case.
If a suitable canonical rotation law is also prescribed a priori,
we can then obtain an exact analytical first integral, with the
corresponding kinematic rotational profile determined a posteriori.

As an illustrative application, in
Sec.~\ref{Schwarzschild}, we consider
a charged perfect fluid with constant
specific charge and constant canonical
specific angular momentum orbiting a
Schwarzschild black hole in an
asymptotically uniform magnetic test field.
In the zero-charge limit, the analytical solution continuously recovers
the standard neutral torus with constant kinematic specific angular
momentum~\cite{Koz-Jar-Abr:1978:AA:}, allowing us to investigate how
varying the constant specific charge affects the structure of the resulting
configurations, in particular the topology of their equipotential
surfaces.

Throughout the paper, we use Gaussian electromagnetic units and the
metric signature $(-,+,+,+)$, and adopt geometrized units with
$G=c=M=1$, where $M$ denotes the mass of the central gravitating body.
\section{Fields, fluid, and Euler equations}
\label{Background and fluid}
We investigate stationary equilibrium configurations of a charged perfect fluid orbiting in gravitational and electromagnetic fields described by the spacetime metric $g_{\mu\nu}$ and the Faraday
tensor $\mathcal{F}_{\mu\nu}$, respectively. Throughout this study, we assume that both fields
are stationary and axisymmetric.
Furthermore, we restrict our analysis to circular spacetimes and adopt Boyer--Lindquist-type coordinates
$x^\mu=(t,r,\theta,\phi)$, with $r$ and $\theta$ chosen to be orthogonal in the meridional plane.
By stationarity and axisymmetry, the metric components depend only on $r$ and $\theta$,
i.e. $g_{\mu\nu}=g_{\mu\nu}(r,\theta)$, and with the above choice of coordinates the spacetime line element takes the form
\begin{equation}
{\mathrm d}s^2=
g_{tt}\,{\mathrm d}t^2
+g_{rr}\,{\mathrm d}r^2
+2g_{t\phi}\,{\mathrm d}t{\mathrm d}\phi
+g_{\phi\phi}\,{\mathrm d}\phi^2
+g_{\theta\theta}\,{\mathrm d}\theta^2.
\label{metric}
\end{equation}

In addition, the fluid is assumed to be non-self-gravitating, meaning that the gravitational
backreaction of both the fluid and its electromagnetic self-field on the spacetime geometry
is neglected. Consequently, the metric is determined by the prescribed
gravitational background, independently of the fluid configuration and the electromagnetic field that it generates.

Next, we decompose the Faraday tensor as
\begin{equation}
    \mathcal{F}^{\mu\nu}
    =
    F^{\mu\nu}
    +
    F_{\mathrm{self}}^{\mu\nu},
\end{equation}
where $F^{\mu\nu}$ represents the background electromagnetic field generated by the central
object, external sources, or both, whereas $F_{\mathrm{self}}^{\mu\nu}$ denotes the
electromagnetic self-field generated by the fluid.
More specifically, the background electromagnetic field is assumed to be source-free within the
region occupied by the fluid, while the self-field is sourced by the fluid four-current $J^\mu$.
Accordingly, in this region, the inhomogeneous part of Maxwell's equations takes the form
\begin{equation}
    \nabla_\nu F^{\mu\nu}=0,
    \qquad
    \nabla_\nu F_{\mathrm{self}}^{\mu\nu}
    =4\pi J^\mu.
\label{Maxwell}
\end{equation}

Moreover, the Faraday tensor can be expressed in terms of the
electromagnetic four-potential $\mathcal{A}_\mu$ through
\begin{equation}
    \mathcal{F}_{\mu\nu}
    =
    \partial_\mu\mathcal{A}_\nu
    -
    \partial_\nu\mathcal{A}_\mu,
\end{equation}
where we choose a stationary and axisymmetric gauge in which
$\partial_t\mathcal{A}_\mu=
\partial_\phi\mathcal{A}_\mu=0$,
i.e. $\mathcal{A}_\mu=\mathcal{A}_\mu(r,\theta)$.
Note that the electromagnetic four-potential $\mathcal{A}_\mu$
includes contributions from both the background field and
the fluid's self-field.
Furthermore, if only the temporal and azimuthal components
of the four-potential are nonvanishing, the Lorenz gauge
condition $\nabla_\mu\mathcal{A}^\mu=0$ is automatically
satisfied in the circular spacetimes considered here.

Neglecting viscosity and radiative processes, we model the matter as a charged perfect fluid,
so that the combined stress-energy tensor of the fluid and the electromagnetic field can be written as
\begin{equation}
    \mathcal{T}^{\mu\nu}
    =
    T^{\mu\nu}
    +
    T_{\mathrm{EM}}^{\mu\nu},
\end{equation}
where
\begin{eqnarray}
    T^{\mu\nu}
    &=&
    (p+\epsilon)U^\mu U^\nu
    +p g^{\mu\nu},\\
    T_{\mathrm{EM}}^{\mu\nu}
    &=&
    \frac{1}{4\pi}
    \left(
    \mathcal{F}^{\mu}{}_{\gamma}
    \mathcal{F}^{\nu\gamma}
    -
    \frac14 g^{\mu\nu}
    \mathcal{F}_{\gamma\delta}
    \mathcal{F}^{\gamma\delta}
    \right).
\end{eqnarray}
Here, $p$ denotes the fluid pressure, excluding electromagnetic stresses, and
$\epsilon=\rho+e$ is the total fluid energy density in the fluid rest frame, with $\rho$ and $e$ representing the
rest-mass and internal-energy densities, respectively. Furthermore, the fluid four-velocity
$U^\mu$ satisfies the normalization condition $U^\mu U_\mu=-1$.

To describe the electric current, we use the relativistic form of Ohm's law,
\begin{equation}
    J^\mu
    =
    q\rho U^\mu
    +
    \sigma\mathcal{F}^{\mu\nu}U_\nu,
\end{equation}
where $\sigma$ denotes the effective electrical conductivity and $q$ is the
specific charge of the fluid, defined as the charge per unit rest mass.
In general, $q$ may vary with position.

A key assumption of our model is that the fluid behaves as a single
effective charged component whose charge carriers move with the local
fluid four-velocity $U^\mu$, so that the current is purely convective.
Within the adopted Ohm's law, we implement this assumption by setting
the effective conductivity to $\sigma=0$, so that the four-current
reduces to
\begin{equation}
    J^\mu=q\rho U^\mu.
\end{equation}

Finally, combining the local conservation law for the stress-energy tensor,
$\nabla_\nu\mathcal{T}^{\mu\nu}=0$, with Maxwell's equations (\ref{Maxwell}), we obtain
the matter balance equation with the Lorentz force density $J^\nu\mathcal{F}_{\mu\nu}$.
Since the current is purely convective, the antisymmetry of the Faraday tensor ensures that
this force density is orthogonal to $U^\mu$. Projecting the matter balance equation
orthogonally to $U^\mu$ then gives the relativistic Euler equations in the form
\begin{equation}
    \partial_\mu p
    +
    U_\mu U^\nu\partial_\nu p
    +
    (p+\epsilon)U^\nu\nabla_\nu U_\mu
    =
    J^\nu\mathcal{F}_{\mu\nu}.
\label{Euler}
\end{equation}

\subsection{Orbiting charged fluid and enthalpy potential}

We further assume that the stationary and axisymmetric equilibrium configurations are
characterized by purely circular fluid motion, so that 
\begin{equation}
    \partial_t U^\mu
    =
    \partial_\phi U^\mu
    =
    0,
    \qquad
    U^r=U^\theta=0.
\end{equation}

Next, we introduce the angular velocity $\Omega$ and the kinematic
specific angular momentum $l$, defined by
\begin{equation}
    \Omega=\frac{U^\phi}{U^t},
    \qquad
    l=-\frac{U_\phi}{U_t},
\label{Ol}
\end{equation}
and these quantities are algebraically related through
\begin{equation}
    \Omega
    =
    -\frac{g_{t\phi}+l g_{tt}}
    {g_{\phi\phi}+l g_{t\phi}}.
\end{equation}
Furthermore, the normalization condition $U^\mu U_\mu=-1$ yields
\begin{equation}
    U_t
    =
    -\sqrt{
    \frac{g_{t\phi}^{\,2}-g_{tt}g_{\phi\phi}}
    {g_{\phi\phi}+2l g_{t\phi}+l^2 g_{tt}}
    },
\end{equation}
where we choose the negative branch for the configurations considered here, for which
$U_t<0$. The azimuthal component of the four-velocity then satisfies $U^\phi=\Omega U^t$.

Since the fluid motion is purely circular, the only potentially nonvanishing components of the
four-current are
\begin{equation}
    J^t=q\rho U^t,
    \qquad
    J^\phi=q\rho U^\phi.
\end{equation}
These components represent the temporal and azimuthal contributions to the convective
four-current, which acts as a source of the electromagnetic self-field.

To express the Euler equations in a more convenient form, we assume a
barotropic equation of state and introduce the enthalpy potential $w$ through
\begin{equation}
    {\mathrm d}w
    =
    \frac{{\mathrm d}p}{p+\epsilon}.
\end{equation}
We further define the relativistic specific enthalpy as
\begin{equation}
    h=\frac{\epsilon+p}{\rho}.
\end{equation}
We assume that the specific entropy and thermodynamic composition are uniform throughout the fluid,
so that the first law of thermodynamics gives ${\mathrm d}p=\rho\,{\mathrm d}h$. Consequently,
we obtain
\begin{equation}
    {\mathrm d}w
    =
    \frac{{\mathrm d}h}{h},
\end{equation}
which, upon integration, yields $w=\ln h+C_w$, where $C_w$
is an arbitrary integration constant. Without loss of generality, we choose $C_w=0$, a normalization
that is particularly convenient for equations of state satisfying $h\to1$ at the fluid surface, as is the case, for instance, for an isentropic polytrope with the standard rest-mass energy normalization.
Thus, we arrive at
\begin{equation}
    w=\ln h,
    \qquad
    {\mathrm e}^w=h=\frac{\epsilon+p}{\rho}.
\end{equation}

Using the quantities $\Omega(r,\theta)$, $l(r,\theta)$, and $w(r,\theta)$, together with the
assumptions introduced above, we can rewrite the radial and polar components of the Euler
equations (\ref{Euler}) as
\begin{eqnarray}
    \partial_r w=
    -\partial_r\ln|U_t|+\frac{\Omega\,\partial_r l}{1-\Omega l}
    +\frac{q}{{\mathrm e}^w}(U^t\partial_r\mathcal{A}_t+U^\phi\partial_r\mathcal{A}_\phi),\nonumber\\
    \partial_\theta w=
    -\partial_\theta\ln|U_t|+\frac{\Omega\,\partial_\theta l}{1-\Omega l}
    +\frac{q}{{\mathrm e}^w}(U^t\partial_\theta\mathcal{A}_t+U^\phi\partial_\theta\mathcal{A}_\phi).\nonumber
\end{eqnarray}
Note that, owing to the purely circular fluid motion,
only the temporal and azimuthal components of the
electromagnetic four-potential enter these equations.
Next, using the normalization condition $U^\mu U_\mu=-1$ together with the definitions
in Eq.~(\ref{Ol}), we obtain
\begin{eqnarray}
U^t=-\frac{1}{U_t(1-\Omega l)},\quad
U^\phi=-\frac{\Omega}{U_t(1-\Omega l)},
\label{utufi}
\end{eqnarray} 
which allows us to write the radial and polar components of the Euler equations in the form
\begin{eqnarray}
    \partial_r w=
    -\partial_r\ln|U_t|+\frac{\Omega\,\partial_r l}{1-\Omega l}
    -\frac{q}{{\mathrm e}^w}\frac{\partial_r\mathcal{A}_t+\Omega\partial_r\mathcal{A}_\phi}{U_t(1-\Omega l)}
    \equiv \mathcal{R},\nonumber\\
    \partial_\theta w=
    -\partial_\theta\ln|U_t|+\frac{\Omega\,\partial_\theta l}{1-\Omega l}
    -\frac{q}{{\mathrm e}^w}\frac{\partial_\theta\mathcal{A}_t+\Omega\partial_\theta\mathcal{A}_\phi}{U_t(1-\Omega l)}
    \equiv \mathcal{T}.
\label{Eulerw}
\end{eqnarray}
The enthalpy potential $w(r,\theta)$ is thus the scalar function to be determined from
Eqs.~(\ref{Eulerw}), which are coupled through the electromagnetic four-potential $\mathcal{A}_\mu$ to Maxwell's equations
for the self-field. Once $w$ is known, the corresponding pressure $p(r,\theta)$ and
rest-mass density $\rho(r,\theta)$ profiles can be reconstructed using the equation of state. Note that for a neutral fluid, $q=0$, or in the absence of an electromagnetic field, these equations reduce to the well-known
hydrodynamic equilibrium equations~\cite{Abr-Jar-Sik:1978:AA:}.

We have used equivalent forms of Eqs.~(\ref{Eulerw}) in our earlier work~\cite{Kov-etal:2020:CQG:},
where we expressed some of the electromagnetic terms differently. The present form, however,
is particularly convenient for the more general analysis developed in the following sections.

\subsection{Integrability and equilibrium tori}
\label{Integrability}
For Eqs.~(\ref{Eulerw}) to admit a common scalar
solution $w(r,\theta)$, their right-hand sides
must satisfy the integrability condition
\begin{equation}
    \frac{\partial\mathcal{R}}{\partial\theta}
    +
    \mathcal{T}\frac{\partial\mathcal{R}}{\partial w}
    =
    \frac{\partial\mathcal{T}}{\partial r}
    +
    \mathcal{R}\frac{\partial\mathcal{T}}{\partial w}.
\label{IC}
\end{equation}
Here, $\mathcal{R}$ and $\mathcal{T}$ are functions of $(r,\theta,w)$,
and their partial derivatives with respect to $r$ and $\theta$ are taken
at fixed $w$. Equation~(\ref{IC}) then follows from the equality of
mixed derivatives, $\partial_r\partial_\theta w =
\partial_\theta\partial_r w$, and expresses the Frobenius integrability
condition for this system.

In general, Eq.~(\ref{IC}) imposes a differential constraint relating the
kinematic specific angular momentum profile $l(r,\theta)$ to the
specific charge profile $q(r,\theta)$, with the angular velocity
$\Omega(r,\theta)$ related algebraically to $l$ through the metric. Since the right-hand sides of Eqs.~(\ref{Eulerw})
may also depend explicitly on $w$, the integrability condition itself
may involve the unknown enthalpy potential.

In practical applications, one may prescribe either the kinematic specific angular momentum profile
or the specific charge profile according to an astrophysical motivation and use the integrability condition
to constrain the other. When this condition also involves the unknown enthalpy potential, it must
be used together with the Euler equations. Furthermore, if the electromagnetic self-field
is present, Maxwell's equations must also be satisfied by the resulting configuration. 

Once the enthalpy potential $w(r,\theta)$ has been obtained, we can examine
its level surfaces,
\begin{equation}
    w(r,\theta)=\mathrm{const}.
\end{equation}
In the meridional plane, a closed contour of $w$ generates a toroidal surface
when rotated about the symmetry axis, provided that the contour does not intersect
the axis. Moreover, under the thermodynamic assumptions introduced above, the
surfaces of constant $w$ coincide with those of constant fluid pressure $p$ and
rest-mass density $\rho$, provided that the corresponding thermodynamic relations
are strictly monotonic. A closed contour corresponding to zero pressure may thus
define the boundary of an equilibrium torus. For equations of state satisfying
$h\to1$ at the surface, this boundary corresponds to $w=0$ with our normalization.

The center of an equilibrium torus corresponds to a local maximum of $w$.
To locate such a maximum, we first impose the necessary stationarity
conditions $\partial_r w=0$ and $\partial_\theta w=0$. Their simultaneous
solutions give the coordinates $(r_{\rm stat},\theta_{\rm stat})$ of the
stationary points. For configurations that are reflection-symmetric about
the equatorial plane, $\partial_\theta w$ vanishes throughout that plane.
To locate the equatorial stationary points, it therefore suffices to impose
the radial condition
\begin{equation}
    \partial_r w|_{(r_{\rm stat},\pi/2)}=0.
\label{con1}
\end{equation}
The same symmetry ensures that the mixed derivative $\partial_{r\theta}w$
also vanishes on the equatorial plane. An equatorial stationary point is
therefore a local maximum if both of the following conditions hold:
\begin{equation}
    \partial_{rr}w|_{(r_{\rm stat},\pi/2)}<0,\qquad \partial_{\theta\theta}w|_{(r_{\rm stat},\pi/2)}<0.
\label{con2}
\end{equation}

However, directly solving the integrability condition in the
presence of a charged fluid and electromagnetic fields generally
represents a considerable challenge, particularly when seeking
broad classes of analytical solutions. On the other hand, the
original differential equations are well suited to numerical
treatments, which can accommodate more general field configurations
and fluid profiles. Since our aim here is to obtain analytical
first integrals, it is advantageous to seek a differential 1-form
representation of the Euler equations (\ref{Eulerw}) that allows
analytical integration under suitable functional assumptions.

With this motivation, we first examine in a more general setting
the kinematic Pfaffian representation of the Euler equations in terms
of kinematic variables and electromagnetic four-potential components, which we used
in our earlier study of a particular class of charged
fluid tori~\cite{Kov-etal:2020:CQG:}. This representation provides a natural starting point for the subsequent
analysis in canonical variables, while also illustrating how the choice
of functional dependencies for the coefficients multiplying the
differentials restricts the classes of solutions that can be obtained
explicitly.

\section{Kinematic representation of the Euler equations}
\label{Kinematic}

As discussed above, the relativistic Euler equations
have been expressed in the form of Eqs.~(\ref{Eulerw}),
which naturally suggests their representation by a
differential 1-form. To this end, we first introduce
the auxiliary charge function
\begin{equation}
    \mathcal{Q}
    =
    \frac{q}{{\mathrm e}^w}
    \frac{\Omega}{U_t(1-\Omega l)}.
\label{Q}
\end{equation}
Using this function, the Euler equations
(\ref{Eulerw}) can be combined into the
Pfaffian differential equation
\begin{equation}
    {\rm d}w
    =
    -{\rm d}\ln|U_t|
    +\frac{\Omega\,{\rm d}l}{1-\Omega l}
    -\frac{\mathcal{Q}}{\Omega}
    {\rm d}\mathcal{A}_t
    -\mathcal{Q}{\rm d}\mathcal{A}_\phi.
\label{PfaffK}
\end{equation}
Here, the differential 1-form is expressed in
terms of the kinematic quantities
$\ln|U_t|$ and $l$, together with the
electromagnetic four-potential components
$\mathcal{A}_t$ and $\mathcal{A}_\phi$.
All these quantities are functions of the
coordinates $(r,\theta)$. Expressions containing
$\mathcal{Q}/\Omega$ are understood in regions
where $\Omega\neq0$, with their regular limit
determined by Eq.~(\ref{Q}).

We used an equivalent kinematic Pfaffian representation in our earlier
studies~\cite{Kov-etal:2014:PRD:,Kov-etal:2020:CQG:}, where we expressed
the auxiliary charge function in a different algebraic form.
For completeness and to establish the mathematical context for the
subsequent analysis, we systematically examine sufficient conditions
for analytical integration and derive first integrals for several
classes of rotational and specific charge profiles.

When the rotational and electromagnetic terms in Eq.~(\ref{PfaffK}) can each be integrated
as functions of their respective variables, $l$, $\mathcal{A}_t$ and $\mathcal{A}_\phi$, the first integral takes the form
\begin{equation}
    w
    =
    -\ln|U_t|
    +\int\frac{\Omega\,{\rm d}l}{1-\Omega l}
    -\int\frac{\mathcal{Q}}{\Omega}
    {\rm d}\mathcal{A}_t
    -\int\mathcal{Q}{\rm d}\mathcal{A}_\phi
    +C.
\label{IPfaffK}
\end{equation}

Such an integration is possible, for example,
if the following functional dependencies
are imposed:
$\Omega=\Omega(l)$,
$\mathcal{Q}=\mathcal{Q}(\mathcal{A}_\phi)$,
and $\mathcal{Q}/\Omega=f(\mathcal{A}_t)$,
where $f$ is a suitable function.
These relations are sufficient for integrating the individual terms separately.
The more general integrability condition for the Euler equations is given by
Eq.~(\ref{IC}). Furthermore, the three functional dependencies must hold simultaneously,
since they involve the same angular velocity $\Omega$ and auxiliary charge function
$\mathcal{Q}$.
The difficulty of satisfying these conditions simultaneously
becomes particularly apparent when both electromagnetic
four-potential components $\mathcal{A}_t$ and
$\mathcal{A}_\phi$ contribute to the Euler equations.
\subsection{First integral for $\Omega={\rm const}$}
Nevertheless, a useful class of analytical
solutions can be obtained by considering
rigid rotation, $\Omega=\Omega_0={\rm const}
\neq0$. In this case, it is convenient to introduce the following
combination of the temporal and azimuthal components of the
electromagnetic four-potential
\begin{equation}
    \mathcal{A}_0
    =
    \mathcal{A}_t+\Omega_0\mathcal{A}_\phi.
\label{A0rigid}
\end{equation}
Using this combination, Eq.~(\ref{PfaffK})
can be rewritten as
\begin{equation}
    {\rm d}w
    =
    -{\rm d}\ln|U_t|
    +\Omega_0\frac{{\rm d}l}{1-\Omega_0 l}
    -\frac{\mathcal{Q}}{\Omega_0}
    {\rm d}\mathcal{A}_0.
\end{equation}
Choosing the functional dependence
$\mathcal{Q}=\mathcal{Q}(\mathcal{A}_0)$,
we obtain the analytical first integral
\begin{equation}
    w
    =
    -\ln|U_t|
    -\ln|1-\Omega_0 l|
    -\frac{1}{\Omega_0}
    \int\mathcal{Q}(\mathcal{A}_0)
    \,{\rm d}\mathcal{A}_0
    +C.
\label{IPfaffKrigid}
\end{equation}
The corresponding specific charge profile
$q(r,\theta)$ is subsequently determined
from Eq.~(\ref{Q}). In general, this
procedure yields a spatially varying
specific charge.
\subsubsection{First integral for $q={\rm const}$ }
In particular, this representation also admits a constant specific
charge, $q=q_0={\rm const}$. To see how this requirement fixes the
auxiliary charge function, we introduce $H={\mathrm e}^w/U^t$.
Using $U^tU_t(1-\Omega_0 l)=-1$ and differentiating the first
integral (\ref{IPfaffKrigid}), we obtain
\begin{equation}
    {\rm d}H
    =
    -\frac{H}{\Omega_0}
    \mathcal Q(\mathcal A_0)
    \,{\rm d}\mathcal A_0.
\end{equation}
Since Eq.~(\ref{Q}) gives $\mathcal Q=-q\Omega_0/H$, this relation
reduces to ${\rm d}H=q\,{\rm d}\mathcal A_0$. For $q=q_0$, direct
integration then yields $H=C+q_0\mathcal A_0$, where $C$ is an
integration constant. The corresponding auxiliary charge function
is therefore
\begin{equation}
    \mathcal{Q}(\mathcal{A}_0)
    =
    -\frac{q_0\Omega_0}
    {C+q_0\mathcal{A}_0},
\label{Qconst}
\end{equation}
which gives the required dependence on $\mathcal A_0$ alone.

Recalling the definition of $H$, we can write the first integral as
\begin{equation}
    \frac{{\mathrm e}^w}{U^t}
    =
    q_0\mathcal{A}_0+C.
\label{IPfaffKconst}
\end{equation}
Equivalently, the first integral can be expressed
directly in terms of the enthalpy potential as
\begin{equation}
w=\ln\!\left[
U^t\left(q_0\mathcal A_0+C\right)
\right].
\label{IPfaffKconstw}
\end{equation}
On the branch with $U^t>0$, the condition $C+q_0\mathcal A_0>0$ ensures that
the specific enthalpy is positive. 

Although rigidly rotating charged fluid tori have been studied
previously~\cite{Kov-etal:2014:PRD:}, here we also prescribe a
constant specific charge, $q=q_0$, which fixes the auxiliary charge
function through Eq.~(\ref{Qconst}).

\subsection{First integral for $\mathcal{A}_t=0$}
Another simplification is possible when
the temporal component of the electromagnetic
four-potential vanishes,
$\mathcal{A}_t=0$.
In this case, Eq.~(\ref{IPfaffK})
reduces to
\begin{equation}
    w
    =
    -\ln|U_t|
    +\int\frac{\Omega\,{\rm d}l}{1-\Omega l}
    -\int\mathcal{Q}
    {\rm d}\mathcal{A}_\phi
    +C.
\label{IPfaffKmag}
\end{equation}
The separate analytical integration
can then be achieved by prescribing
the functional dependencies
$\Omega=\Omega(l)$ and
$\mathcal{Q}=\mathcal{Q}(\mathcal{A}_\phi)$.
At this stage, the two functional forms can be chosen independently for the purpose
of integrating the Euler equations. The resulting configuration must, however, be
physically admissible and must also satisfy Maxwell's equations if the electromagnetic
self-field is included.

In this approach, the specific charge is not
prescribed directly. Instead, its spatial
distribution is recovered from the auxiliary
charge function $\mathcal{Q}$ through Eq.~(\ref{Q}).
Consequently, even relatively simple
choices of the rotation law and
electromagnetic field generally lead
to a varying specific charge, $q=q(r,\theta)$.
\subsection{First integral for $l={\rm const}$}
Returning now to the general Pfaffian equation (\ref{PfaffK}), with both electromagnetic
four-potential components retained, we can also consider a different simplification and prescribe a
constant kinematic specific angular momentum, $l=l_0={\rm const}$. The angular velocity
may still vary throughout the fluid, but the term proportional to ${\rm d}l$ vanishes,
and Eq.~(\ref{PfaffK}) gives
\begin{equation}
    {\rm d}(-{\mathrm e}^w U_t)
    =
    \frac{q}{1-\Omega l_0}
    \left(
    {\rm d}\mathcal A_t+
    \Omega\,{\rm d}\mathcal A_\phi
    \right).
\label{EulerKlconstgeneral}
\end{equation}

A sufficient condition for separate
analytical integration of the
electromagnetic terms is
\begin{equation}
    \frac{q}{1-\Omega l_0}
    =F(\mathcal A_t),
    \qquad
    \frac{q\Omega}{1-\Omega l_0}
    =G(\mathcal A_\phi),
\label{ICKlconstgeneral}
\end{equation}
where $F(\mathcal A_t)$ and $G(\mathcal A_\phi)$ are the functional
coefficients of ${\rm d}\mathcal A_t$ and ${\rm d}\mathcal A_\phi$,
respectively, in Eq.~(\ref{EulerKlconstgeneral}).
Under these conditions, we obtain
the first integral
\begin{equation}
\begin{aligned}
    w={}&-\ln|U_t|\\
    &+\ln\left[
    C+\int F(\mathcal A_t)
    \,{\rm d}\mathcal A_t
    +\int G(\mathcal A_\phi)
    \,{\rm d}\mathcal A_\phi
    \right].
\end{aligned}
\label{IPfaffKlconstgeneral}
\end{equation}
The argument of the second logarithm
is required to be positive.

The two functional conditions in
Eq.~(\ref{ICKlconstgeneral}) are
not generally independent, since
they involve the same specific
charge $q$ and angular velocity
$\Omega$. For $l=l_0$, the latter
is determined by the spacetime
metric. Consequently, both
conditions must be satisfied
simultaneously for the prescribed
electromagnetic configuration.
\subsubsection{First integral for $\mathcal{A}_t=0$}
If the temporal component of the electromagnetic four-potential is constant throughout the fluid
region, we may choose a gauge in which $\mathcal A_t=0$. Eq.~(\ref{EulerKlconstgeneral})
then reduces to
\begin{equation}
    {\rm d}(-{\mathrm e}^w U_t)
    =
    \frac{q\Omega}{1-\Omega l_0}
    {\rm d}\mathcal A_\phi.
\label{EulerKlconst}
\end{equation}
In this case, the sufficient
integrability condition simplifies to
\begin{equation}
    \frac{q\Omega}{1-\Omega l_0}
    =
    G(\mathcal A_\phi),
\label{ICKlconst}
\end{equation}
yielding
\begin{equation}
    w=-\ln|U_t|
    +\ln\left[
    C+\int G(\mathcal A_\phi)
    \,{\rm d}\mathcal A_\phi
    \right].
\label{IPfaffKlconst}
\end{equation}
This first integral determines
the enthalpy potential once the
electromagnetic field and the
corresponding function $G$
are specified. The specific charge $q$ is then constrained by
Eq.~(\ref{ICKlconst}) and may vary spatially.

Related charged-fluid configurations with constant kinematic specific
angular momentum in Schwarzschild spacetime have previously been studied
both in a dipolar magnetic field~\cite{Kov-etal:2016:PRD:} and around
a black hole carrying a test electric charge in an asymptotically
uniform magnetic field~\cite{Tro-etal:2020:PRD:}. These studies
illustrate the nontrivial relationship between the prescribed auxiliary
charge function and the resulting specific charge profile.
\subsection{Approximate first integral for $q={\rm const}, \mathcal{A}_t=0$, $\Omega\neq{\rm const}$}
We now consider the converse approach, in which the specific charge
profile is prescribed in advance and the rotation law must be chosen
to satisfy the sufficient conditions for analytical integration.
To illustrate why this construction can be more involved even when
the temporal component of the electromagnetic four-potential vanishes,
we revisit our earlier construction from the perspective of a
prescribed constant specific charge.

In particular, let us prescribe a constant
specific charge, $q=q_0={\rm const}\neq0$.
According to Eq.~(\ref{Q}), the auxiliary
charge function must then satisfy
\begin{equation}
    \mathcal{Q}
    =
    \frac{q_0}{{\mathrm e}^w}
    \frac{\Omega}{U_t(1-\Omega l)}.
\label{Qprescribed}
\end{equation}

For $\mathcal{A}_t=0$, we again adopt the functional dependencies
$\Omega=\Omega(l)$ and $\mathcal{Q}=\mathcal{Q}(\mathcal{A}_\phi)$
to integrate the rotational and electromagnetic terms separately.
However, these dependencies can no longer
be prescribed independently, since
Eq.~(\ref{Qprescribed}) relates the
auxiliary charge function to the rotational
profile and the unknown enthalpy
potential $w(r,\theta)$.

The situation simplifies in the cold-fluid approximation, in which $p\ll\rho$
and $\epsilon\simeq\rho$, so that $h={\rm e}^w$ is close to unity. To leading
order, we may therefore replace $h^{-1}$ by unity in the electromagnetic term
while retaining the gradient of the enthalpy potential in the Euler equations. Using the
normalization identity $U^tU_t(1-\Omega l)=-1$, we then obtain
\begin{equation}
    \mathcal{Q}
    \simeq
    -q_0\Omega U^t.
\end{equation}
Thus, to this order, the auxiliary charge function is independent of the enthalpy potential. Nevertheless,
the required functional dependence
$\mathcal{Q}=\mathcal{Q}(\mathcal{A}_\phi)$
still constrains the admissible rotation
laws and electromagnetic field
configurations.

An instructive example is provided by our earlier
work~\cite{Kov-etal:2020:CQG:}, where we considered a charged
fluid orbiting a Schwarzschild black hole in an asymptotically
uniform magnetic test field. In that construction, the resulting
specific charge profile was $q=q_0{\rm e}^w$, approaching
a constant in the cold-fluid limit.
Here, we consider the same rotation law and electromagnetic
field, prescribing $q=q_0$ from the outset and employing
the cold-fluid approximation.
In this case, the metric component $g_{t\phi}$ vanishes,
and the electromagnetic four-potential satisfies
$\mathcal{A}_\phi=(B/2)g_{\phi\phi}$,
where $B$ denotes the asymptotic magnetic-field strength.

For the rotation law
$\Omega=k/l$, with $0<k<1$,
the normalization of the four-velocity
gives, for positive angular velocity,
\begin{equation}
    \Omega U^t
    =
    \sqrt{\frac{k}{1-k}}
    \frac{1}{\sqrt{g_{\phi\phi}}}.
\end{equation}
Consequently, in the cold-fluid
approximation,
\begin{equation}
    \mathcal{Q}
    \simeq
    -q_0\sqrt{\frac{k}{1-k}}
    \frac{1}{\sqrt{g_{\phi\phi}}}.
\end{equation}
Since $\mathcal{A}_\phi=(B/2)g_{\phi\phi}$, the auxiliary charge function
$\mathcal{Q}$ can be expressed as a function of $\mathcal{A}_\phi$ alone
within the cold-fluid approximation. Furthermore, the rotation law
$\Omega l=k$ gives $\Omega/(1-\Omega l)=k/[(1-k)l]$, so that the rotational
term in Eq.~(\ref{IPfaffKmag}) can also be integrated directly.
Combining the two contributions, we thus obtain the approximate first
integral for a fluid with constant specific charge $q=q_0$,
\begin{equation}
   w\simeq-\ln|U_t|
    +\frac{k}{1-k}\ln|l|
    +q_0 B\sqrt{\frac{k}{1-k}}\sqrt{g_{\phi\phi}}+C,
\label{IPfaffKcold}
\end{equation}
where $C$ is an integration constant.

Importantly, this result relies on
the particular combination of the
rotation law, the vanishing metric
component $g_{t\phi}$, and the
functional dependence
$\mathcal{A}_\phi\propto g_{\phi\phi}$.
Although these conditions are satisfied
in the Schwarzschild configuration
considered above, they are not
generally fulfilled in rotating
spacetimes. Furthermore, in the neutral
limit $q_0\to0$, the equatorial stationary
point of the enthalpy potential obtained
from Eq.~(\ref{IPfaffKcold}) is a radial
minimum. Indeed, at the radius determined
by Eq.~(\ref{con1}), the radial second
derivative is positive, whereas
Eq.~(\ref{con2}) requires it to be negative
for a nondegenerate local maximum.
Consequently, this construction does not
recover an equilibrium torus in the
neutral limit.

Moreover, beyond the cold-fluid
approximation, the factor
${\mathrm e}^{-w}$ in
Eq.~(\ref{Qprescribed}) introduces
an additional dependence on the
unknown enthalpy potential, making
the construction of analytical
first integrals with prescribed
specific charge profiles more involved.

Thus, although the kinematic Pfaffian representation provides a useful
framework for deriving analytical first integrals, a choice of functional
dependencies that permits separate integration of the individual terms
can considerably restrict the classes of solutions that can be obtained
explicitly. This is particularly
relevant when the specific charge is to
be prescribed in advance, rather than
determined from the resulting equilibrium
solution. A constant specific charge
provides a simple and physically
motivated example of such a prescription.
These considerations motivate the
alternative Pfaffian representation
of the Euler equations developed
in the following section.
\section{Canonical representation of the Euler equations}
\label{Canonical Pfaffian}

We begin by rewriting the Euler equations
(\ref{Eulerw}) in the equivalent form
\begin{equation}
\begin{aligned}
    \partial_\mu w
    ={}
    -\frac{\partial_\mu U_t}{U_t}
    +\frac{\Omega\,\partial_\mu l}{1-\Omega l}
    -\frac{q}{{\mathrm e}^w}
    \frac{\partial_\mu\mathcal{A}_t+
    \Omega\partial_\mu\mathcal{A}_\phi}
    {U_t(1-\Omega l)},
\end{aligned}
\label{Eulerwc}
\end{equation}
where $\mu=r,\theta$.
Our aim is to derive an alternative Pfaffian representation of the Euler
equations in terms of canonical momenta and the specific charge $q$.
This choice is motivated by the preceding section, where we saw that
prescribing the specific charge profile can restrict the rotation laws
for which the terms in the kinematic representation can be integrated separately.

Before introducing the canonical momenta,
we first rearrange Eq.~(\ref{Eulerwc}).
Using the definition $l=-U_\phi/U_t$,
we obtain
\begin{equation}
    \partial_\mu U_\phi
    =
    -(U_t\partial_\mu l
    +l\partial_\mu U_t).
\end{equation}
Consequently,
\begin{equation}
\begin{aligned}
    \partial_\mu U_t+
    \Omega\partial_\mu U_\phi
    ={}&
    (1-\Omega l)\partial_\mu U_t
    -\Omega U_t\partial_\mu l.
\end{aligned}
\end{equation}
Multiplying Eq.~(\ref{Eulerwc}) by
$U_t(1-\Omega l)$ and using the
preceding relation, we obtain
\begin{equation}
\begin{aligned}
    \mathbb{L}_\mu
    &\equiv
    U_t(1-\Omega l)\partial_\mu w\\
    &=-(\partial_\mu U_t+
    \Omega\partial_\mu U_\phi)
    -\frac{q}{{\mathrm e}^w}
    (\partial_\mu\mathcal{A}_t+
    \Omega\partial_\mu\mathcal{A}_\phi)
    \equiv\mathbb{R}_\mu.
\end{aligned}
\label{Eulerwcr}
\end{equation}
This rearranged form provides a convenient
starting point for the following analysis.

\subsection{Derivation of the canonical representation}
We begin by introducing the temporal and azimuthal components of the specific canonical
momentum,
\begin{equation}
    \pi_t={\mathrm e}^wU_t
    +q\mathcal A_t, \qquad
    \pi_\phi={\mathrm e}^wU_\phi
    +q\mathcal A_\phi.
\label{concan}
\end{equation}
To retain the enthalpy potential $w$ as the dependent variable, we further introduce
the enthalpy-normalized components $\Pi_t=\pi_t/{\mathrm e}^w$ and
$\Pi_\phi=\pi_\phi/{\mathrm e}^w$, so that
\begin{equation}
  \Pi_t=U_t+\frac{q}{{\mathrm e}^w}\mathcal{A}_t,\quad 
  \Pi_\phi=U_\phi+\frac{q}{{\mathrm e}^w}\mathcal{A}_\phi.
\label{can}
\end{equation}

For convenience, we further define
the scalar combinations
\begin{equation}
    \Pi=\Pi_t+\Omega\Pi_\phi,
    \qquad
    \mathcal{A}
    =\mathcal{A}_t+\Omega\mathcal{A}_\phi.
\label{cancomb}
\end{equation}
Using Eqs.~(\ref{can}) and (\ref{cancomb}), together with the relation
$U_\phi=-lU_t$, we can see that 
\begin{equation}
    U_t(1-\Omega l)
    =
    \Pi-\frac{q}{{\mathrm e}^w}\mathcal{A}.
\label{canrelation}
\end{equation}

Returning now to Eq.~(\ref{Eulerwcr}), we can use Eq.~(\ref{canrelation})
to express its left-hand side as
\begin{equation}
\begin{aligned}
    \mathbb{L}_\mu
    =
    \left(
    \Pi-\frac{q}{{\mathrm e}^w}
    \mathcal{A}
    \right)\partial_\mu w
    =
    \Pi\partial_\mu w
    -\frac{q}{{\mathrm e}^w}
    \mathcal{A}\partial_\mu w.
\end{aligned}
\label{Lcanonical}
\end{equation}
On the other hand, by differentiating the definitions in Eq.~(\ref{can})
and using $\partial_\mu({\mathrm e}^{-w})
=-{\mathrm e}^{-w}\partial_\mu w$, we can write the right-hand side of
Eq.~(\ref{Eulerwcr}) in the following form
\begin{equation}
\begin{aligned}
    \mathbb{R}_\mu
    ={}&
    -\partial_\mu\Pi_t
    -\Omega\partial_\mu\Pi_\phi
    -\frac{q}{{\mathrm e}^w}
    \mathcal{A}\partial_\mu w
    +\frac{\mathcal{A}}{{\mathrm e}^w}
    \partial_\mu q,
\end{aligned}
\label{Rcanonical}
\end{equation}
as shown in the Appendix.
Since $\mathbb{L}_\mu=\mathbb{R}_\mu$,
the terms proportional to
$\mathcal{A}\partial_\mu w$ cancel,
yielding
\begin{equation}
\begin{aligned}
    \Pi\partial_\mu w
    ={}&
    -\partial_\mu\Pi_t
    -\Omega\partial_\mu\Pi_\phi
    +\frac{\mathcal{A}}{{\mathrm e}^w}
    \partial_\mu q.
\end{aligned}
\label{EulerwcCanonical}
\end{equation}
Thus, the Euler equations can be
written in the form
\begin{equation}
\begin{aligned}
    \partial_\mu w
    ={}&
    -\frac{\partial_\mu\Pi_t+
    \Omega\partial_\mu\Pi_\phi}{\Pi}
    +\frac{\mathcal{A}}{{\mathrm e}^w\Pi}
    \partial_\mu q.
\end{aligned}
\label{Eulerwc1}
\end{equation}

We now seek to rewrite the first term
on the right-hand side of
Eq.~(\ref{Eulerwc1}) so that it
contains a rotational contribution
analogous to
$\Omega\partial_\mu l/(1-\Omega l)$
in Eq.~(\ref{Eulerwc}).
For this purpose, we introduce the
canonical specific angular momentum
\begin{equation}
    \tilde{l}
    =
    -\frac{\Pi_\phi}{\Pi_t}.
\label{canl}
\end{equation}
Since the canonical momenta contain the electromagnetic
four-potential, the canonical specific angular momentum
$\tilde l$ is generally gauge dependent. Consequently,
any prescription of $\tilde l$ or of a rotation law
involving $\tilde l$ refers to a particular choice of gauge.

From the definition of $\tilde l$, we obtain
\begin{equation}
    1-\Omega\tilde{l}
    =
    \frac{\Pi}{\Pi_t},\quad 
    \partial_\mu\tilde{l}
    =
    -\frac{
    \Pi_t\partial_\mu\Pi_\phi-
    \Pi_\phi\partial_\mu\Pi_t
    }{\Pi_t^2},
\end{equation}
which allows us to write the rotational term as
\begin{equation}
    \frac{\Omega\partial_\mu\tilde{l}}
    {1-\Omega\tilde{l}}
    =
    -\frac{\Omega(
    \Pi_t\partial_\mu\Pi_\phi-
    \Pi_\phi\partial_\mu\Pi_t)}
    {\Pi_t\Pi}.
\label{Oll}
\end{equation}

The next step is a decomposition of the first term
in Eq.~(\ref{Eulerwc1}) so that it contains the
rotational term (\ref{Oll})
and a remaining term $X_\mu$, 
\begin{equation}
\begin{aligned}
    -\frac{\partial_\mu\Pi_t+
    \Omega\partial_\mu\Pi_\phi}{\Pi}
    =
   \frac{\Omega\partial_\mu\tilde{l}}
    {1-\Omega\tilde{l}}+X_\mu.
\end{aligned}
\label{Xdecomp}
\end{equation}
Using Eq.~(\ref{Oll}), we obtain
\begin{equation}
\begin{aligned}
    X_\mu
    =
    -\frac{\partial_\mu\Pi_t+
    \Omega\partial_\mu\Pi_\phi}{\Pi}
    +\frac{\Omega(
    \Pi_t\partial_\mu\Pi_\phi-
    \Pi_\phi\partial_\mu\Pi_t)}
    {\Pi_t\Pi}.
\end{aligned}
\end{equation}
After simplification, this reduces to
\begin{equation}
    X_\mu
    =
    -\frac{\partial_\mu\Pi_t}{\Pi_t}
    =
    -\partial_\mu\ln|\Pi_t|.
\label{Xresult}
\end{equation}
Substituting this result into
Eq.~(\ref{Xdecomp}), and subsequently
into Eq.~(\ref{Eulerwc1}), we obtain
\begin{equation}
\begin{aligned}
    \partial_\mu w
    =
    -\partial_\mu\ln|\Pi_t|
    +\frac{\Omega\partial_\mu\tilde{l}}
    {1-\Omega\tilde{l}}
    +\tilde{\mathcal{Q}}\partial_\mu q,
\end{aligned}
\label{Eulerwc2}
\end{equation}
where we have defined the functional coefficient 
\begin{equation}
    \tilde{\mathcal{Q}}
    =
    \frac{1}{{\mathrm e}^w}
    \frac{\mathcal{A}}{\Pi}.
\label{Qcanonical}
\end{equation}
The canonical Pfaffian representation derived below
is understood in regions where $\Pi_t\neq0$ and $\Pi\neq0$.

Finally, the canonical Pfaffian
representation of the Euler equations
takes the form
\begin{equation}
    {\rm d}w
    =
    -{\rm d}\ln|\Pi_t|
    +\frac{\Omega\,{\rm d}\tilde{l}}
    {1-\Omega\tilde{l}}
    +\tilde{\mathcal{Q}}\,{\rm d}q.
\label{PfaffC}
\end{equation}
The principal advantage of this representation is that the last term is
proportional to the differential of the specific charge, ${\rm d}q$,
while the canonical momenta incorporate the temporal and azimuthal
components of the electromagnetic four-potential.
Consequently, this representation is particularly convenient for investigating
equilibrium configurations with a prescribed specific charge profile,
especially when $q={\rm const}$.

Moreover, the same equilibrium condition can be expressed directly in terms
of the canonical momenta $\pi_t$ and $\pi_\phi$. To see this, we multiply
Eq.~(\ref{EulerwcCanonical}) by ${\mathrm e}^w$. Multiplying its radial and
polar components by ${\rm d}r$ and ${\rm d}\theta$, respectively, and adding
the resulting expressions, we obtain
\begin{equation}
    {\mathrm e}^w\left(
    {\rm d}\Pi_t+\Omega\,{\rm d}\Pi_\phi
    +\Pi\,{\rm d}w
    \right)
    =
    \mathcal A\,{\rm d}q.
\end{equation}
Since $\Pi=\Pi_t+\Omega\Pi_\phi$, the product rule allows us to write
the left-hand side as the sum of ${\rm d}({\mathrm e}^w\Pi_t)$ and
$\Omega\,{\rm d}({\mathrm e}^w\Pi_\phi)$. Recalling that $\pi_t={\mathrm e}^w\Pi_t$ and $\pi_\phi={\mathrm e}^w\Pi_\phi$,
and using the definition of $\mathcal A$, we can thus write
Eq.~(\ref{PfaffC}) in the equivalent form
\begin{equation}
    {\rm d}\pi_t+\Omega\,{\rm d}\pi_\phi
    =
    (\mathcal{A}_t+
    \Omega\mathcal{A}_\phi)\,{\rm d}q.
\label{EulerCE}
\end{equation}
This relation holds for a general rotational profile. In particular,
when the specific charge is constant, the right-hand side vanishes.
If this constant is nonzero, the electromagnetic four-potential
still enters through the canonical momenta.

\subsection{First integrals for $q=0$}

We first consider a neutral fluid, $q=0$, in order to verify that
the canonical Pfaffian representation
(\ref{PfaffC}) reproduces the well-known
results for stationary and axisymmetric
rotating perfect fluids.
In this case, the enthalpy-normalized canonical momenta defined in
Eq.~(\ref{can}) reduce to the corresponding four-velocity components,
$\Pi_t=U_t$ and $\Pi_\phi=U_\phi$, so that the canonical specific angular
momentum coincides with its kinematic counterpart, $\tilde{l}=l$.
Since ${\rm d}q=0$, Eq.~(\ref{PfaffC}) therefore reduces to
\begin{equation}
    {\rm d}w
    =
    -{\rm d}\ln|U_t|
    +\frac{\Omega\,{\rm d}l}{1-\Omega l}.
\label{PfaffCneutral}
\end{equation}

A sufficient condition for direct integration of Eq.~(\ref{PfaffCneutral})
is the functional dependence $\Omega=\Omega(l)$. The rotational term can
then be integrated with respect to $l$, yielding the standard hydrodynamic
first integral~\cite{Koz-Jar-Abr:1978:AA:}
\begin{equation}
    w
    =
    -\ln|U_t|
    +\int\frac{\Omega(l)}
    {1-\Omega(l)l}\,{\rm d}l+C.
\label{IPfaffCneutral}
\end{equation}

For a fluid with constant kinematic specific angular momentum, $l=l_0={\rm const}$,
we have ${\rm d}l=0$ throughout the fluid. The rotational term in
Eq.~(\ref{PfaffCneutral}) then vanishes, even if the angular velocity
varies with position, and direct integration gives
\begin{equation}
    w=-\ln|U_t|+C.
\label{IPfaffCneutralconst}
\end{equation}
Thus, for $q=0$, the kinematic and canonical Pfaffian representations
coincide and yield the same hydrodynamic first integrals.

\subsection{First integrals for $q={\rm const}$}
\label{Canonical Pfaffian q=const}

We now consider equilibrium configurations
with a prescribed constant specific charge,
$q=q_0={\rm const}\neq0$. This case
demonstrates an important advantage of the
canonical Pfaffian representation, since
${\rm d}q=0$ and Eq.~(\ref{PfaffC})
reduces to
\begin{equation}
    {\rm d}w
    =
    -{\rm d}\ln|\Pi_t|
    +\frac{\Omega\,{\rm d}\tilde{l}}
    {1-\Omega\tilde{l}}.
\label{PfaffCconst}
\end{equation}
Remarkably, this equation has the same
formal structure as the corresponding
Euler equations for a neutral fluid,
Eq.~(\ref{PfaffCneutral}), with the
kinematic quantities replaced by their
canonical counterparts.
A sufficient condition for direct
analytical integration is the functional
dependence $\Omega=\Omega(\tilde{l})$,
which yields the first integral
\begin{equation}
    w
    =
    -\ln|\Pi_t|
    +\int
    \frac{\Omega(\tilde{l})}
    {1-\Omega(\tilde{l})\tilde{l}}
    {\rm d}\tilde{l}
    +C.
\label{IPfaffCconst}
\end{equation}

Furthermore, using the relation
$\pi_t={\mathrm e}^w\Pi_t$,
we have
\begin{equation}
    w+\ln|\Pi_t|=\ln|\pi_t|.
\end{equation}
Consequently, the first integral
(\ref{IPfaffCconst}) can be expressed
equivalently as
\begin{equation}
    \ln|\pi_t|
    -
    \int
    \frac{\Omega(\tilde{l})}
    {1-\Omega(\tilde{l})\tilde{l}}
    {\rm d}\tilde{l}
    =C.
\label{IPfaffCpi}
\end{equation}

Importantly, these first integrals
are obtained without any approximation
of the relativistic specific enthalpy
and remain formally applicable when
both the temporal and azimuthal components
of the electromagnetic four-potential are
present. The electromagnetic contribution
is incorporated into the canonical
momenta rather than appearing as a
separate differential term.

Nevertheless, the canonical quantities $\Pi_t$, $\pi_t$, and $\tilde{l}$
generally depend on the unknown enthalpy potential $w$. Through the
prescribed rotation law $\Omega=\Omega(\tilde{l})$, the angular velocity
may therefore also depend on $w$. Consequently, Eqs.~(\ref{IPfaffCconst})
and (\ref{IPfaffCpi}) generally determine $w(r,\theta)$ implicitly.
Moreover, the prescribed rotation law must be consistent with the
definitions of the canonical quantities and with the spacetime metric
and electromagnetic field.

A particularly simple case is obtained
when the canonical specific angular
momentum is also constant,
$\tilde l=\tilde l_0={\rm const}$.
The rotational term in
Eq.~(\ref{PfaffCconst}) then vanishes,
and the first integral reduces to
\begin{equation}
    w=-\ln|\Pi_t|+C.
\label{IPfaffCconstl}
\end{equation}
Equivalently, using
$\pi_t={\mathrm e}^w\Pi_t$, we obtain
\begin{equation}
    \pi_t=\pm{\mathrm e}^C.
\label{IPfaffCconstpi}
\end{equation}
The sign is fixed on each connected
region where $\Pi_t\neq0$.
Since $\tilde l=-\pi_\phi/\pi_t$,
the azimuthal component of the specific canonical
momentum is also constant,
$\pi_\phi=\mp\tilde l_0{\mathrm e}^C$.

Furthermore, these conditions also
determine the kinematic specific
angular momentum. Indeed, the definitions of the canonical momenta give
$l=-(\pi_\phi-q_0\mathcal A_\phi)/(\pi_t-q_0\mathcal A_t)$.
Substituting $\pi_\phi=-\tilde l_0\pi_t$ and the two branches of
Eq.~(\ref{IPfaffCconstpi}), we obtain
\begin{equation}
    l=
    \frac{
    \tilde l_0{\mathrm e}^C
    \pm q_0\mathcal A_\phi
    }{
    {\mathrm e}^C
    \mp q_0\mathcal A_t
    },
\label{lCconst}
\end{equation}
where the signs correspond to those
in Eq.~(\ref{IPfaffCconstpi}).
Thus, for prescribed values of $q_0$ and $\tilde l_0$,
the kinematic specific angular momentum is determined
algebraically by the electromagnetic four-potential
and the integration constant, rather than being
prescribed independently.

In the particular case
$\mathcal A_t=0$, we have
$\Pi_t=U_t<0$, so the negative
sign applies. Eq.~(\ref{lCconst})
then simplifies to
\begin{equation}
    l=\tilde l_0-
    \frac{q_0}{{\mathrm e}^C}
    \mathcal A_\phi.
\label{lCconstmag}
\end{equation}

The more general case of constant
canonical specific angular momentum
with a spatially varying specific
charge is considered in the following
subsection.
\subsection{First integral for $\tilde{l}={\rm const}$}

We now consider the complementary case
of constant canonical specific angular
momentum,
$\tilde{l}=\tilde{l}_0={\rm const}$,
without assuming a constant specific
charge $q$.
Under this assumption, the rotational
term in the canonical Pfaffian
representation (\ref{PfaffC}) vanishes,
and the Euler equations reduce to
\begin{equation}
    {\rm d}w
    =
    -{\rm d}\ln|\Pi_t|
    +\tilde{\mathcal{Q}}\,{\rm d}q.
\label{PfaffClconst}
\end{equation}
A sufficient condition for direct
analytical integration is the functional
dependence
$\tilde{\mathcal{Q}}=\tilde{\mathcal{Q}}(q)$.
We then obtain the first integral
\begin{equation}
    w
    =
    -\ln|\Pi_t|
    +\int\tilde{\mathcal{Q}}(q)\,{\rm d}q
    +C.
\label{IPfaffClconst}
\end{equation}

An alternative form can be obtained
by using the relation
$\pi_t={\mathrm e}^w\Pi_t$.
From the definition (\ref{Qcanonical})
and the identity
$\Pi=\Pi_t(1-\Omega\tilde{l}_0)$,
we have
\begin{equation}
    \tilde{\mathcal{Q}}
    =
    \frac{\mathcal{A}}
    {\pi_t(1-\Omega\tilde{l}_0)}.
\end{equation}
Consequently, Eq.~(\ref{PfaffClconst})
can be rewritten as
\begin{equation}
    {\rm d}\pi_t
    =
    \frac{\mathcal{A}_t+
    \Omega\mathcal{A}_\phi}
    {1-\Omega\tilde{l}_0}\,{\rm d}q.
\label{EulerClconstpi}
\end{equation}
This equation suggests the alternative
functional condition
\begin{equation}
    \frac{\mathcal{A}_t+
    \Omega\mathcal{A}_\phi}
    {1-\Omega\tilde{l}_0}
    =F(q),
\label{ICClconst}
\end{equation}
where the functional coefficient of ${\rm d}q$ in
Eq.~(\ref{EulerClconstpi}) is prescribed as a function $F(q)$
of the specific charge alone.

Under this condition,
Eq.~(\ref{EulerClconstpi}) can be
integrated directly, yielding
\begin{equation}
    \pi_t
    =
    \int F(q)\,{\rm d}q+C.
\end{equation}
Finally, using the definition
$\pi_t={\mathrm e}^wU_t+
q\mathcal{A}_t$, we obtain
the first integral in terms of
the enthalpy potential,
\begin{equation}
    w
    =-\ln|U_t|+
    \ln\Big|
    \int F(q)\,{\rm d}q
    -q\mathcal{A}_t+C\Big|.
\label{IPfaffClconstF}
\end{equation}
For the configurations considered here,
where $U_t<0$, the physically admissible
branch requires
$\int F(q)\,{\rm d}q-q\mathcal A_t+C<0$,
consistently with the definition
$\pi_t-q\mathcal A_t
={\mathrm e}^wU_t$.
Furthermore, the assumption
$\tilde{l}=\tilde{l}_0={\rm const}$
implies
$\pi_\phi=-\tilde{l}_0\pi_t$.
Thus, the prescribed canonical
specific angular momentum imposes
an additional relation between
the canonical momenta.

The resulting first integrals
demonstrate that the canonical
Pfaffian representation permits
analytical integration without
requiring a constant specific charge.
In particular, the functional
condition (\ref{ICClconst})
provides a convenient alternative
to prescribing
$\tilde{\mathcal{Q}}=\tilde{\mathcal{Q}}(q)$
directly.
For regular solutions with $\pi_t\neq0$,
these two functional prescriptions
are equivalent, since
$F(q)=\pi_t\tilde{\mathcal Q}(q)$
and $\pi_t$ is itself a function
of $q$ under either prescription.

Once $q(r,\theta)$, $F(q)$, and the integration constant are specified, the first
integral determines $\pi_t$, while the prescribed value of $\tilde l_0$ fixes
$\pi_\phi=-\tilde l_0\pi_t$. For a given metric and electromagnetic four-potential, the normalization
of the four-velocity then determines the specific enthalpy algebraically,
provided that the reconstructed momentum admits a timelike, future-directed
four-velocity. The resulting angular velocity must also satisfy
Eq.~(\ref{ICClconst}). Furthermore, if the self-field is included, the electromagnetic four-potential must be determined consistently with Maxwell's equations.

In the particular case where
the specific charge is also constant,
$q=q_0={\rm const}$,
Eq.~(\ref{PfaffClconst}) reduces to
\begin{equation}
    w=-\ln|\Pi_t|+C,
\end{equation}
recovering the result obtained
in the preceding subsection.

\subsection{Further first integrals and equivalence of the two representations}
\subsubsection{First integral for $l={\rm const}$}
We next consider equilibrium configurations
with constant kinematic specific angular
momentum, $l=l_0={\rm const}$, while
allowing a spatially varying specific
charge $q(r,\theta)$. For charged fluids,
this assumption is generally distinct
from the condition
$\tilde{l}=\tilde{l}_0={\rm const}$
considered in the preceding subsection.

To apply Eq.~(\ref{EulerCE}) to these configurations, we first note that
$l=-U_\phi/U_t=l_0$ implies $U_\phi+l_0U_t=0$. It then follows from
the definitions of the canonical momenta in Eq.~(\ref{concan}) that
\begin{equation}
    \pi_\phi+l_0\pi_t
    =
    q(\mathcal{A}_\phi+l_0\mathcal{A}_t).
\label{Clkinrelation}
\end{equation}
Since $l_0$ is constant, differentiating Eq.~(\ref{Clkinrelation}) gives
\begin{equation}
\begin{aligned}
    {\rm d}\pi_\phi
    =
    -l_0\,{\rm d}\pi_t
    +(\mathcal{A}_\phi+l_0\mathcal{A}_t)
    \,{\rm d}q
    +q\,{\rm d}(\mathcal{A}_\phi
    +l_0\mathcal{A}_t).
\end{aligned}
\end{equation}
Substituting this expression for ${\rm d}\pi_\phi$ into Eq.~(\ref{EulerCE})
and collecting the terms proportional to ${\rm d}\pi_t$ and ${\rm d}q$,
we obtain
\begin{equation}
    {\rm d}\pi_t
    =
    \mathcal{A}_t\,{\rm d}q
    -
    q\frac{\Omega}{1-\Omega l_0}
    {\rm d}(\mathcal{A}_\phi+l_0\mathcal{A}_t).
\label{EulerClkinpi}
\end{equation}
To express this relation in terms of the enthalpy potential, we now use
$\pi_t={\mathrm e}^wU_t+q\mathcal{A}_t$. Upon differentiation, the term
$\mathcal{A}_t\,{\rm d}q$ cancels with the corresponding term in
Eq.~(\ref{EulerClkinpi}), and we are left with
\begin{equation}
    {\rm d}(-{\mathrm e}^wU_t)
    =
    \frac{q}{1-\Omega l_0}
    \left(
    {\rm d}\mathcal{A}_t+
    \Omega\,{\rm d}\mathcal{A}_\phi
    \right).
\label{EulerClkinw}
\end{equation}
Equation~(\ref{EulerClkinw}) coincides with Eq.~(\ref{EulerKlconstgeneral}),
obtained previously from the kinematic Pfaffian representation. Consequently,
the sufficient integrability conditions in Eq.~(\ref{ICKlconstgeneral})
yield the same first integral, Eq.~(\ref{IPfaffKlconstgeneral}).
In the special case $\mathcal A_t=0$, the remaining sufficient
condition for analytical integration is given by
Eq.~(\ref{ICKlconst}), and we recover the first integral
(\ref{IPfaffKlconst}).
\subsubsection{First integral for $\Omega={\rm const}$}
For rigid rotation, $\Omega=\Omega_0={\rm const}$, the left-hand side of
Eq.~(\ref{EulerCE}) is the differential of $\pi_t+\Omega_0\pi_\phi$.
Using the normalization of the four-velocity, we can write this combination
as $-{\mathrm e}^w/U^t+q\mathcal A_0$. Upon differentiation, the terms
proportional to ${\rm d}q$ cancel, and we obtain
\begin{equation}
    {\rm d}\left(
    \frac{{\mathrm e}^w}{U^t}
    \right)
    =
    q\,{\rm d}\mathcal A_0.
\label{EulerCrigidq}
\end{equation}
The functional dependence
$q=q(\mathcal A_0)$ is sufficient
for direct integration, yielding
\begin{equation}
    w=\ln\left[
    U^t\left(
    \int q(\mathcal A_0)
    \,{\rm d}\mathcal A_0
    +C\right)
    \right].
\label{IPfaffCrigidq}
\end{equation}

This general first integral is equivalent
to Eq.~(\ref{IPfaffKrigid}) obtained
from the kinematic representation.
Indeed, the relation
\begin{equation}
    \mathcal Q
    =
    -\frac{\Omega_0 q U^t}
    {{\mathrm e}^w}
\end{equation}
together with Eq.~(\ref{EulerCrigidq}) shows why the two prescriptions are
equivalent. If $q=q(\mathcal A_0)$, then ${\mathrm e}^w/U^t$ is also a
function of $\mathcal A_0$, and so is $\mathcal Q$. Conversely, prescribing
$\mathcal Q(\mathcal A_0)$ gives
${\rm d}\ln({\mathrm e}^w/U^t)
=-(\mathcal Q/\Omega_0)\,{\rm d}\mathcal A_0$,
which determines ${\mathrm e}^w/U^t$ and hence $q$ as functions of
$\mathcal A_0$ on each regular branch with $\Omega_0\neq0$.
Thus, for $\Omega_0\neq0$, the two representations yield the same
class of analytically integrable rigidly rotating configurations.
In particular, if the specific charge is also constant, $q=q_0$,
Eq.~(\ref{IPfaffCrigidq}) reduces to the first integral
(\ref{IPfaffKconstw}) previously obtained in the kinematic representation.
\subsubsection{First integral for $\mathcal{A}_t=0$}
We can also recover the more general
kinematic first integral
(\ref{IPfaffKmag}) for
$\mathcal A_t=0$, without assuming
constant kinematic specific angular
momentum.
In this case, the canonical momenta
satisfy
\begin{equation}
    \pi_t={\mathrm e}^wU_t,
    \qquad
    \pi_\phi=-l\pi_t+q\mathcal A_\phi.
\end{equation}
Substituting these relations into
Eq.~(\ref{EulerCE}), we obtain
\begin{equation}
    (1-\Omega l)\,{\rm d}\pi_t
    -\Omega\pi_t\,{\rm d}l
    +\Omega q\,{\rm d}\mathcal A_\phi=0.
\end{equation}
Dividing by $\pi_t(1-\Omega l)$
and using the definition
(\ref{Q}), which in this case
can be written as
\begin{equation}
    \mathcal Q
    =
    \frac{q\Omega}
    {\pi_t(1-\Omega l)},
\end{equation}
we find
\begin{equation}
    {\rm d}\ln|\pi_t|
    =
    \frac{\Omega\,{\rm d}l}{1-\Omega l}
    -\mathcal Q\,{\rm d}\mathcal A_\phi.
\end{equation}
The functional dependencies
$\Omega=\Omega(l)$ and
$\mathcal Q=\mathcal Q(\mathcal A_\phi)$
are therefore sufficient for direct
analytical integration. Using
$\pi_t={\mathrm e}^wU_t$, we recover
the first integral
(\ref{IPfaffKmag}) obtained previously
from the kinematic Pfaffian representation.
Thus, the canonical representation also
reproduces this general class of
analytically integrable configurations
with a vanishing temporal component
of the electromagnetic four-potential.

\section{Tori in Schwarzschild spacetime with a uniform magnetic field}
\label{Schwarzschild}

To illustrate the applicability of the canonical Pfaffian representation, we consider a charged
perfect fluid orbiting a Schwarzschild black
hole immersed in an asymptotically uniform
magnetic test field. We prescribe a constant
specific charge, $q=q_0={\rm const}$, and
constant canonical specific angular momentum,
$\tilde l=\tilde l_0={\rm const}$.
As demonstrated by Eq.~(\ref{IPfaffCconstl}),
these assumptions lead to a particularly
simple exact first integral of the
relativistic Euler equations, without
requiring the cold-fluid approximation.
This class of equilibrium configurations is of particular interest
because it provides a natural connection
to standard neutral tori with
constant kinematic specific angular
momentum. We use this property to examine how
the enthalpy potential profile
and the corresponding equipotential
geometry change as the constant specific charge
is varied at fixed background magnetic
field.

For the Schwarzschild spacetime, we choose the standard Schwarzschild
coordinates $(t,r,\theta,\phi)$, which are of the Boyer--Lindquist type
adopted above. In these coordinates, the spacetime line element takes
the form
\begin{equation}
\begin{aligned}
    {\rm d}s^2={}&
    -\left(1-\frac{2}{r}\right)
    {\rm d}t^2
    +\left(1-\frac{2}{r}\right)^{-1}
    {\rm d}r^2\\
    &+r^2{\rm d}\theta^2
    +r^2\sin^2\theta\,{\rm d}\phi^2,
\end{aligned}
\label{Schwmetric}
\end{equation}
and for the asymptotically uniform magnetic test field
considered here~\cite{Wal:1974:PRD:}, the temporal and azimuthal
components of the electromagnetic four-potential can be written as
\begin{equation}
    \mathcal A_t=0,\qquad
    \mathcal A_\phi=\frac{B}{2}g_{\phi\phi},
\label{SchwA}
\end{equation}
where $B>0$ denotes the asymptotic
magnetic-field strength. With this
sign convention, the magnetic field
is directed along the positive
symmetry axis, corresponding to
decreasing $\theta$ at the equatorial
plane.
In this illustrative model, the
electromagnetic self-field of the fluid
is neglected, and the background
spacetime is assumed to remain
unaffected by the magnetic field.

For the assumed constant specific charge and constant canonical
specific angular momentum, we can directly employ the first integral
(\ref{IPfaffCconstl}), which, since
$\mathcal A_t=0$, gives
\begin{equation}
    w=-\ln|U_t|+C
    =-\ln\sqrt{
    \frac{-g_{tt}g_{\phi\phi}}
    {g_{\phi\phi}+g_{tt}l^2}
    }+C.
\label{SchwFirstIntegral}
\end{equation}
Furthermore, since Eq.~(\ref{SchwFirstIntegral})
implies
${\mathrm e}^wU_t=-{\mathrm e}^C$,
the relation (\ref{lCconstmag}),
together with Eq.~(\ref{SchwA}),
yields
\begin{equation}
    l=\tilde l_0-\beta g_{\phi\phi},
\label{SchwRotationBeta}
\end{equation}
where we introduce the constant
\begin{equation}
    \beta=\frac{q_0B}{2{\mathrm e}^C}.
\label{SchwBeta}
\end{equation}
With the adopted orientation $B>0$,
positive and negative values of $\beta$
correspond to positive and negative
specific charges, respectively.
Thus, once $\tilde l_0$, $q_0$, $C$, and the background magnetic field
are specified, Eq.~(\ref{SchwRotationBeta}) determines the kinematic
specific angular momentum profile throughout the fluid.

Substituting Eq.~(\ref{SchwRotationBeta})
into Eq.~(\ref{SchwFirstIntegral}),
we obtain the explicit enthalpy potential
\begin{equation}
    w=
    -\ln\sqrt{
    \frac{-g_{tt}g_{\phi\phi}}
    {g_{\phi\phi}+g_{tt}
    (\tilde l_0-\beta g_{\phi\phi})^2}
    }+C,
\label{SchwEnthalpyBeta}
\end{equation}
which is valid only in regions where
the circular fluid four-velocity
is timelike, requiring
$g_{\phi\phi}+g_{tt}l^2>0$.
For an equation of state satisfying
$h=1$ at vanishing pressure,
the fluid boundary is determined by
$w=0$. A toroidal fluid configuration
can therefore be constructed from
a bounded connected region with
$w>0$, enclosed by a closed
$w=0$ surface.

In our earlier construction with the particular rotation law
$\Omega=k/l$~\cite{Kov-etal:2020:CQG:}, the resulting specific
charge profile approaches a constant in the cold-fluid limit.
In the present solution, however, the specific charge is exactly
constant while the full relativistic specific enthalpy
$h={\mathrm e}^w$ is retained.
Moreover, the present choice of constant
canonical specific angular momentum
provides a continuous neutral limit
in which the standard neutral torus
with constant kinematic specific angular
momentum is recovered.
For fixed $B$, $C$, and $\tilde l_0$,
the limit $q_0\to0$ corresponds to
$\beta\to0$. Consequently,
Eq.~(\ref{SchwRotationBeta}) gives
\begin{equation}
    l\rightarrow\tilde l_0
    \equiv l_0,
\label{SchwNeutralRotation}
\end{equation}
while the enthalpy potential becomes
\begin{equation}
\begin{aligned}
    w\rightarrow{}&
    -\ln\sqrt{
    \frac{-g_{tt}g_{\phi\phi}}
    {g_{\phi\phi}+g_{tt}l_0^2}
    }+C
    =-\ln|U_t(l_0)|+C.
\end{aligned}
\label{SchwNeutralEnthalpy}
\end{equation}
This is precisely the standard first
integral for a neutral perfect-fluid
torus with constant kinematic specific
angular momentum. The charged-fluid
solution therefore possesses a
continuous neutral limit without
requiring any approximation of the
relativistic specific enthalpy. 

\begin{figure}[t!]
\includegraphics[width=0.9\hsize]{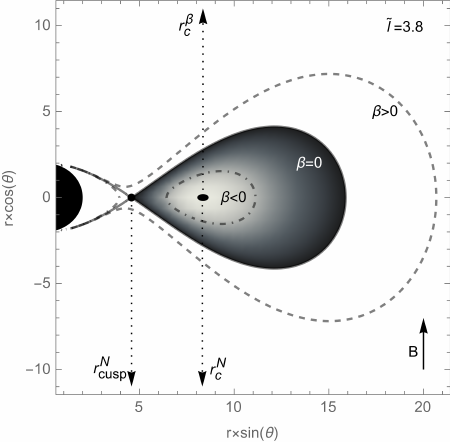}
\caption{
Meridional sections of the $w=0$ equipotential surfaces for neutral
($\beta=0$, solid), positively charged ($\beta=+2\times10^{-3}$, dashed),
and negatively charged ($\beta=-2\times10^{-3}$, dot-dashed) perfect
fluids with constant canonical specific angular momentum $\tilde l_0=3.8$
orbiting a Schwarzschild black hole in an asymptotically uniform magnetic
test field directed along the positive symmetry axis ($B>0$).
The common integration constant $C\doteq-0.0416$ gives a critical
neutral torus with its cusp at $r_{\rm cusp}^{\rm N}\doteq4.5760$ and its
center at $r_{\rm c}^{\rm N}\doteq8.3529$, both in the equatorial plane
($\theta=\pi/2$). The negatively charged torus underfills its Roche
lobe and has a closed toroidal surface. For positive charge, the
Roche lobe is overfilled and the $w=0$ equipotential opens toward
the black hole, so there is no closed equilibrium torus for the chosen
parameters. The outer local maximum of the enthalpy potential, which
marks the torus center in the neutral and negatively charged cases,
lies at $r_{\rm c}^{\beta}\doteq8.3228$ in both charged cases, slightly
closer to the black hole than in the neutral case. This shift is illustrated in Fig.~\ref{Fig:2} together with the
corresponding equatorial profiles of the enthalpy potential.}
\label{Fig:1}
\end{figure}

To illustrate the effect of the electromagnetic interaction on the geometry
of the equipotential surfaces, we compare three configurations with
$\beta=-2\times10^{-3}$, $\beta=0$, and $\beta=+2\times10^{-3}$,
keeping $\tilde l_0=3.8$ and $C$ fixed. For each of these configurations,
we show a meridional section of the $w=0$ equipotential surface in
Fig.~\ref{Fig:1}.
\begin{figure*}[t!]
\includegraphics[width=\hsize]{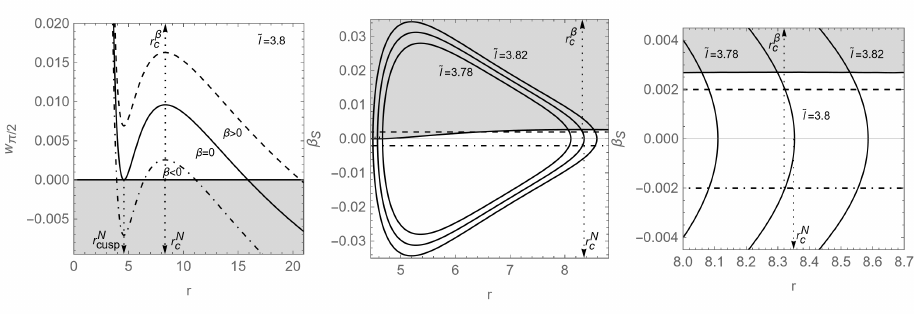}
\caption{
\textit{Left panel.} Equatorial radial profiles of the enthalpy potential
$w(r,\pi/2)$ for the neutral ($\beta=0$, solid), positively charged
($\beta=+2\times10^{-3}$, dashed), and negatively charged
($\beta=-2\times10^{-3}$, dot-dashed) fluids shown in Fig.~\ref{Fig:1}.
The radial profiles cross or touch the level $w=0$ where the
corresponding equipotential surfaces meet the equatorial plane.
When closed, these surfaces define the fluid boundaries.
The gray shading marks the region below this level, $w<0$.
A saddle point forms a cusp of the fluid boundary only if it lies on
the $w=0$ surface, as in the critical neutral configuration, where
the profile is tangent to this level at $r_{\rm cusp}^{\rm N}\doteq4.5760$.
\textit{Middle and right panels.} Radial profiles of the two branches
of $\beta_{\rm stat}(r)$ for three values of the constant canonical
specific angular momentum, $\tilde l_0=3.78$, $3.8$, and $3.82$,
with $\tilde l_0=3.8$ as in Fig.~\ref{Fig:1}. The horizontal dashed
and dot-dashed lines indicate $\beta=+2\times10^{-3}$ and
$\beta=-2\times10^{-3}$, respectively. Their intersections with the
corresponding branches give the equatorial radii of the stationary
points of the enthalpy potential. These radii are the same for opposite values of $\beta$
of equal magnitude and differ from those of the neutral
configuration. The gray shading indicates where $w<0$ in
the equatorial plane for $\tilde l_0=3.8$ and $C\doteq-0.0416$, as
in Fig.~\ref{Fig:1}. This region lies outside the physically admissible
fluid domain, although the enthalpy potential may still have stationary
points there.}
\label{Fig:2}
\end{figure*}

The choice of a common integration constant has a direct interpretation
in the canonical representation. Since $\mathcal A_t=0$, the first integral,
together with the definition $\tilde l_0=-\pi_\phi/\pi_t$, gives
\begin{equation}
    \pi_t={\mathrm e}^wU_t
    =-{\mathrm e}^C,
    \qquad
    \pi_\phi=\tilde l_0{\mathrm e}^C.
\end{equation}
Thus, by fixing $C$ and $\tilde l_0$, we keep both the temporal and
azimuthal components of the specific canonical momentum fixed across
all three configurations. In particular, ${\mathrm e}^C=-\pi_t$ is
the specific canonical energy associated with stationarity in the
adopted gauge.

We choose $C$ such that the neutral configuration, $\beta=0$,
corresponds to a critical torus whose $w=0$ surface passes through
the cusp,
\begin{equation}
    w(r_{\rm cusp}^{\rm N},\pi/2)=0.
\end{equation}
For $\tilde l_0=3.8$, the cusp coincides with the inner saddle point
of $w$ at $r_{\rm s}^{\rm N}=r_{\rm cusp}^{\rm N}\doteq4.5760$ (a local minimum
of the equatorial profile), while the outer local maximum of $w$
determines the location of the torus center at $r_{\rm c}^{\rm N}\doteq8.3529$.
The superscript ${\rm N}$ refers to the
neutral critical configuration ($\beta=0$).
The condition $w(r_{\rm cusp}^{\rm N},\pi/2)=0$ then fixes the integration
constant, giving
\begin{equation}
    {\mathrm e}^C\doteq0.9592,
    \qquad
    C\doteq-0.0416.
\end{equation}

More generally, to locate the stationary points of the equatorial
enthalpy potential profile, we can apply condition~(\ref{con1}) to
Eq.~(\ref{SchwEnthalpyBeta}) and solve for $\beta$. This gives
\begin{equation}
    \beta=\beta_{\rm stat}(r)
    \equiv
    \pm\frac{
    \sqrt{\tilde l_0^2(r-2)^2-r^3}
    }{r^2(r-2)}.
\label{SchwStationaryPoints}
\end{equation}
The behavior of the two branches of $\beta_{\rm stat}(r)$ is shown
in the middle and right panels of Fig.~\ref{Fig:2}, while the left
panel shows the equatorial enthalpy potential profiles for the three
configurations in Fig.~\ref{Fig:1}. The branches are real where the
radicand is nonnegative and differ only in sign. For the values of
$\tilde l_0$ considered here, the smaller-radius solution gives the
equatorial saddle point at $r_{\rm s}$, while the larger-radius
solution gives the outer local maximum of the enthalpy potential
at $r_{\rm c}$. Thus, reversing the sign of $\beta$ leaves both radii
unchanged, although the enthalpy potential at each point generally
changes. This follows from the fact that the only term odd in $\beta$
in the expression for ${\rm e}^{2(w-C)}$ is
$2\beta\tilde l_0$, which is independent of position.

For $\tilde l_0=3.8$ and $\beta=\pm2\times10^{-3}$,
Eq.~(\ref{SchwStationaryPoints}) gives the same
inner saddle-point radius,
$r_{\rm s}^{\beta}\doteq4.5770$,
and the same radial position of the outer local
maximum of the enthalpy potential,
$r_{\rm c}^{\beta}\doteq8.3228$,
for both charged cases.
Here, the superscript $\beta$ refers to the two
charged configurations differing only in the
sign of $\beta$.
In contrast to the neutral critical configuration,
neither charged saddle point lies on the $w=0$
level and hence neither forms a cusp of that surface.

Although the enthalpy potential profile
varies continuously with $\beta$,
the topology of its $w=0$
equipotential changes at the critical
neutral configuration.
For $\beta=+2\times10^{-3}$,
corresponding to positive specific
charge, the enthalpy potential at the saddle
point becomes positive,
$w_{\rm s}\doteq0.0069$.
The Roche lobe is therefore overfilled,
and the $w=0$ equipotential
opens toward the black hole.
Conversely, for $\beta=-2\times10^{-3}$, corresponding to negative specific
charge, the saddle point lies below the surface level,
$w_{\rm s}\doteq-0.0071$, while the outer maximum remains above it,
$w_{\rm c}\doteq0.0026$. The closed $w=0$ surface surrounding this
maximum therefore bounds an equilibrium torus that underfills its Roche lobe.
The neutral configuration, $\beta=0$, lies at
the critical transition between
these two cases.

As shown in the left panel of Fig.~\ref{Fig:2}, the equatorial
enthalpy potential profile of the critical neutral torus is tangent
to the level $w=0$ at the inner saddle point, $r_{\rm cusp}^{\rm N}$. For the chosen positive $\beta$, the saddle point lies above this level, whereas for negative $\beta$ it lies below it. The middle and right panels of Fig.~\ref{Fig:2} display the positive and negative branches of $\beta_{\rm stat}(r)$ for $\tilde l_0=3.78$, $3.8$, and $3.82$, illustrating how the radial positions of the stationary points depend on $\beta$ and $\tilde l_0$.
In particular, the outer local maximum of the enthalpy potential lies
closer to the black hole in both charged cases than in the neutral
case, and its radial position is the same for the two signs of $\beta$.

This comparison demonstrates both
the continuous transition to the
neutral-fluid limit and the change
in equipotential topology induced
by electromagnetic coupling, while
the canonical momenta are held fixed.
For the positively charged case considered here, the $w=0$ equipotential
opens toward the black hole, so the overfilled configuration has no closed
toroidal fluid boundary at the chosen values of $C$ and $\tilde l_0$.
\section{Discussion and conclusions}
\label{Discussion}
We have examined the integrability of the relativistic Euler equations
for stationary, axisymmetric configurations of a charged perfect fluid
in circular motion. A central question in constructing such equilibria is how to prescribe
the rotational profile and the specific charge $q$ of the fluid.
In the kinematic Pfaffian representation, one may choose a rotation law
relating the angular velocity $\Omega$ to the kinematic specific angular
momentum $l$ and an auxiliary charge function $\mathcal Q$ that together
permit analytical integration. The specific charge profile can then be
recovered from the resulting equilibrium.

To address the converse problem, in which $q$ is
prescribed from the outset, we have developed an equivalent
canonical Pfaffian representation based on the temporal and
azimuthal components of the specific canonical momentum,
$\pi_t$ and $\pi_\phi$, and on the specific charge $q$. Table~\ref{tab:firstintegrals} summarizes the principal exact first
integrals for the enthalpy potential $w$ in both representations and
the assumptions under which they are obtained.

\begin{table*}[t]
\caption{
Kinematic (K) and canonical (C) Pfaffian representations of the
Euler equations and selected exact first integrals for the enthalpy potential $w$. K/C denotes a
result derived in both representations. 
Here, $l$ and $\tilde l=-\Pi_\phi/\Pi_t$ denote the kinematic and
canonical specific angular momenta, respectively, and $\Pi_t$ and
$\Pi_\phi$ are the enthalpy-normalized canonical momenta. We use
$\Pi=\Pi_t+\Omega\Pi_\phi$, $\mathcal A=\mathcal A_t+\Omega\mathcal A_\phi$,
and $\mathcal A_0=\mathcal A_t+\Omega_0\mathcal A_\phi$. Both boldface rows give canonical results for a prescribed constant
specific charge $q=q_0$. The second additionally assumes constant
canonical specific angular momentum, $\tilde l=\tilde l_0$. Both $q_0$ and $\Omega_0$ denote nonzero constants. The integration constant $C$ may differ between equivalent
forms of the same first integral.
}
\label{tab:firstintegrals}
\begingroup
\small
\setlength{\tabcolsep}{3pt}
\renewcommand{\arraystretch}{1.25}

\newcommand{\FCcell}[1]{%
\parbox[c]{0.15\textwidth}{\raggedright #1}}

\newcommand{\ICcell}[1]{%
\parbox[c]{0.245\textwidth}{\raggedright\footnotesize #1}}

\newcommand{\FIcell}[1]{%
\parbox[c]{0.4\textwidth}{\raggedright #1}}

\begin{tabular}{@{}llll@{}}
\hline\hline

\multicolumn{4}{@{}l}{%
\textbf{Pfaffian representations}
}
\\[3pt]

\multicolumn{2}{@{}l}{%
\parbox[t]{0.40\textwidth}{%
\raggedright
\textit{Kinematic (K):}\par
$\displaystyle
\begin{aligned}[t]
{\rm d}w={}&-{\rm d}\ln|U_t|
+\frac{\Omega\,{\rm d}l}{1-\Omega l}-\frac{\mathcal Q}{\Omega}
\,{\rm d}\mathcal A_t
-\mathcal Q\,{\rm d}\mathcal A_\phi
\end{aligned}$
}}
&
\multicolumn{2}{l@{}}{%
\parbox[t]{0.45\textwidth}{%
\raggedright
\textit{Canonical (C):}\par
$\displaystyle
\begin{aligned}[t]
{\rm d}w={}&-{\rm d}\ln|\Pi_t|
+\frac{\Omega\,{\rm d}\tilde l}
{1-\Omega\tilde l}+\tilde{\mathcal Q}\,{\rm d}q
\end{aligned}$
}}
\\[6pt]

\hline

\FCcell{Model assumptions}
& \ICcell{Sufficient integrability conditions}
& \FIcell{Analytical first integral}
& Deriv.
\\
\hline

\FCcell{$q=0$}
& \ICcell{$\Omega=\Omega(l)$}
& \FIcell{$\displaystyle
w=-\ln|U_t|
+\int\frac{\Omega(l)}{1-\Omega(l)l}
\,{\rm d}l+C$}
& K/C
\\[5pt]

\FCcell{$q=0$, $l=l_0$}
& \ICcell{No additional condition}
& \FIcell{$\displaystyle
w=-\ln|U_t|+C$}
& K/C
\\[5pt]

\FCcell{$\Omega=\Omega_0$}
& \ICcell{$\displaystyle
\begin{aligned}[t]
&\text{K: }\mathcal Q
=-\frac{q\Omega_0 U^t}{{\rm e}^w}
=\mathcal Q(\mathcal A_0),\\
&\text{C: }q=q(\mathcal A_0)
\end{aligned}$}
& \FIcell{$\displaystyle
\begin{aligned}[t]
\text{K: }w={}&\ln U^t
-\frac{1}{\Omega_0}
\int\mathcal Q(\mathcal A_0)
\,{\rm d}\mathcal A_0+C\\
\text{C: }w={}&
\ln\!\Big[
U^t\left(
\int q(\mathcal A_0)
\,{\rm d}\mathcal A_0+C
\right)\Big]
\end{aligned}$}
& K/C
\\[5pt]

\FCcell{$\Omega=\Omega_0$, $q=q_0$}
& \ICcell{No additional condition}
& \FIcell{$\displaystyle
w=\ln\!\left[
U^t(q_0\mathcal A_0+C)
\right]$}
& K/C
\\[5pt]

\FCcell{$l=l_0$}
& \ICcell{$\displaystyle
\begin{aligned}[t]
\frac{q}{1-\Omega l_0}
&=F(\mathcal A_t),\, \text{and}\\
\frac{q\Omega}{1-\Omega l_0}
&=G(\mathcal A_\phi)
\end{aligned}$}
& \FIcell{$\displaystyle
\begin{aligned}[t]
w={}&-\ln|U_t|
+\ln\!\Big[
C+\int F(\mathcal A_t)
\,{\rm d}\mathcal A_t\\
&\qquad
+\int G(\mathcal A_\phi)
\,{\rm d}\mathcal A_\phi
\Big]
\end{aligned}$}
& K/C
\\[5pt]

\FCcell{$l=l_0$, $\mathcal A_t=0$}
& \ICcell{$\displaystyle
\frac{q\Omega}{1-\Omega l_0}
=G(\mathcal A_\phi)$}
& \FIcell{$\displaystyle
\begin{aligned}[t]
w={}&-\ln|U_t|
+\ln\!\Big[
\int G(\mathcal A_\phi)
\,{\rm d}\mathcal A_\phi
+C\Big]
\end{aligned}$}
& K/C
\\[5pt]

\FCcell{$\mathcal A_t=0$}
& \ICcell{$\displaystyle
\begin{aligned}[t]
\Omega&=\Omega(l),\\
\mathcal Q
&=-\frac{q\Omega U^t}{{\rm e}^w}
=\mathcal Q(\mathcal A_\phi)
\end{aligned}$}
& \FIcell{$\displaystyle
\begin{aligned}[t]
w={}&-\ln|U_t|
+\int\frac{\Omega(l)}{1-\Omega(l)l}
\,{\rm d}l\\
&-\int\mathcal Q(\mathcal A_\phi)
\,{\rm d}\mathcal A_\phi+C
\end{aligned}$}
& K/C
\\[5pt]

\FCcell{\bfseries\boldmath $q=q_0$}
& \ICcell{\bfseries\boldmath
$\Omega=\Omega(\tilde l)$}
& \FIcell{\bfseries\boldmath
$\displaystyle
\begin{aligned}[t]
w=-\ln|\Pi_t|
+\int
\frac{\Omega(\tilde l)}
{1-\Omega(\tilde l)\tilde l}
\,{\rm d}\tilde l+C
\end{aligned}$}
& \textbf{C}
\\[5pt]

\FCcell{\bfseries\boldmath
$q=q_0$, $\tilde l=\tilde l_0$}
& \ICcell{\bfseries
No additional condition}
& \FIcell{\bfseries\boldmath
$\displaystyle
w=-\ln|\Pi_t|+C$}
& \textbf{C}
\\[5pt]

\FCcell{$\tilde l=\tilde l_0$}
& \ICcell{$\displaystyle
\begin{aligned}[t]
&\tilde{\mathcal Q}
=\frac{\mathcal A}{{\rm e}^w\Pi}
=\tilde{\mathcal Q}(q), \,\text{or}\\
&
\frac{\mathcal A}{1-\Omega\tilde l_0}
=F(q)
\end{aligned}$}
& \FIcell{$\displaystyle
\begin{aligned}[t]
&w=-\ln|\Pi_t|
+\int\tilde{\mathcal Q}(q)\,{\rm d}q
+C,\, \text{or}\\
&w=-\ln|U_t|+
\ln\!\Big|
\int F(q)\,{\rm d}q-q\mathcal A_t+C
\Big|
\end{aligned}$}
& C
\\

\hline\hline
\end{tabular}
\endgroup
\end{table*}

In the kinematic representation, the right-hand side of the Pfaffian
equation contains four differential terms involving ${\rm d}\ln|U_t|$,
${\rm d}l$, ${\rm d}\mathcal A_t$, and ${\rm d}\mathcal A_\phi$.
A rotation law $\Omega=\Omega(l)$ allows the rotational term to be
integrated directly. When both electromagnetic four-potential components
contribute, choosing $\mathcal Q$ as a function of $\mathcal A_\phi$
allows the term in ${\rm d}\mathcal A_\phi$ to be integrated directly.
However, for separate integration, the functional coefficient
$-\mathcal Q/\Omega$ of ${\rm d}\mathcal A_t$ must also be
expressible as a function of $\mathcal A_t$ alone. The auxiliary charge function and the rotation
law must therefore be chosen together. Once the enthalpy potential $w$
is known, the specific charge profile $q$ follows from the definition
of $\mathcal Q$ and generally varies with position.

Prescribing $q=q_0$ from the outset makes this choice more restrictive,
since the definition of $\mathcal Q$ then relates it to both the
rotational profile and the unknown $w$. Even when $\mathcal A_t=0$, integrating the remaining electromagnetic
term separately still requires a rotation law compatible with the
prescribed dependence $\mathcal Q=\mathcal Q(\mathcal A_\phi)$. In our earlier construction~\cite{Kov-etal:2020:CQG:}, we prescribed
the differential rotation law $\Omega l=k$ in Schwarzschild spacetime
with an asymptotically uniform magnetic test field. For this configuration, the resulting specific charge profile
approaches a constant in the cold-fluid limit. In the present analysis, we found no
analogous differentially rotating solution by this procedure for more
general metrics or for more complex electromagnetic fields, including
those with an electric component.

Revisiting the kinematic representation has, however, led us to an
exact first integral for rigid rotation with constant specific charge.
This is possible because the constant angular velocity allows the two
electromagnetic terms to be combined into a single term involving
${\rm d}\mathcal A_0$, where
$\mathcal A_0=\mathcal A_t+\Omega_0\mathcal A_\phi$.
Prescribing $q=q_0$ then fixes the auxiliary charge function.
Thus, both potential components can contribute, and the full
relativistic specific enthalpy is retained. More generally, when the specific charge varies with
$\mathcal A_0$, the kinematic and canonical representations
yield the same class of analytically integrable rigidly
rotating configurations on each regular branch with
$\Omega_0\neq0$.

In the canonical representation, the right-hand side of the Pfaffian
equation contains three differential terms involving
${\rm d}\ln|\Pi_t|$, ${\rm d}\tilde l$, and ${\rm d}q$. This form is particularly useful when $q$ is prescribed from the outset,
since setting $q=q_0$ eliminates the term in ${\rm d}q$ for any
rotational profile. The remaining
two terms have the same formal structure as in the neutral-fluid
equation, while the temporal and azimuthal components of the electromagnetic
four-potential still enter the canonical momenta for nonzero $q$.

For constant specific charge, a canonical rotation law
$\Omega=\Omega(\tilde l)$ permits direct integration even
for differential rotation, without invoking the cold-fluid
approximation. If $\tilde l=\tilde{l}_0$, direct integration
is also possible for a varying specific charge whenever the functional
coefficient of ${\rm d}q$ depends on $q$ alone. The resulting first
integral may determine the enthalpy potential only implicitly, since
the canonical variables can themselves depend on $w$.

Thus, although the two representations are mathematically
equivalent, the different choices of rotational and specific
charge profiles entering the respective sufficient integrability
conditions lead to only partially overlapping classes of
analytical solutions of the Euler equations.

As an illustration, we obtained an explicit enthalpy potential $w$ for a
charged perfect fluid with $q=q_0$ and $\tilde{l}=\tilde{l}_0$ orbiting a Schwarzschild black hole in an
asymptotically uniform magnetic test field. The solution retains the full
relativistic specific enthalpy. As $q_0\to0$, $l\to\tilde{l}_0$ throughout the fluid, and
the solution continuously recovers the standard neutral torus.
We chose the neutral torus to be critical and varied the specific charge
at fixed $B$, $C$, and $\tilde l_0$, thereby preserving both components
of the specific canonical momentum in the adopted gauge. For the two charged cases, reversing the sign of $\beta$ leaves the equatorial radii of the outer local maximum
and the inner saddle point of the enthalpy potential unchanged. The value of the potential at the saddle,
however, differs in sign. For the adopted field orientation, the
negatively charged torus underfills its Roche lobe and has a closed
$w=0$ surface, whereas in the positively charged configuration the
Roche lobe is overfilled and the $w=0$ equipotential opens toward
the black hole.

The way in which the potentials enter the canonical first integral
is also useful when considering the electromagnetic self-field of the
fluid. 
For constant $q$ and $\tilde l$, the temporal and azimuthal components
of the self-field four-potential, $A^{\rm self}_t$ and
$A^{\rm self}_\phi$, enter the canonical momenta through the
electromagnetic four-potential $\mathcal{A}_\mu$, and the first
integral (\ref{IPfaffCconstl}) retains its form.
Thus, if the electromagnetic four-potential is updated during an iterative
calculation, the same first integral can be used to determine the
updated fluid equilibrium without separately integrating terms
involving ${\rm d}\mathcal A_t$ and ${\rm d}\mathcal A_\phi$. 

As a first step, the canonical representation could be combined
with an approximation of the magnetic self-field by that of a
circular current loop whose strength is estimated from the
azimuthal current profile of the torus. A self-consistent model would also
include the electric field generated by the fluid charge and would
determine the field and the fluid equilibrium together through
Maxwell's equations and the Euler equations.

The explicit profiles of the enthalpy potential and the surface locations
obtained in the test-field example provide benchmarks for numerical
equilibrium calculations. Furthermore, configurations with a closed
fluid boundary can serve as initial data for dynamical simulations
that adopt the same fluid and field assumptions. Such simulations
could also be used to study the stability of tori with constant
canonical specific angular momentum.

A starting point for such a study is the Newtonian linear
stability analysis of rotating charged fluids~\cite{Sch-etal:2024:PRD:},
which shows how the specific charge profile enters the stability
conditions.\footnote{Note that the term
``nonconductive fluid'' used in that study is potentially
misleading, since a purely convective current does not by itself
imply vanishing microscopic conductivity. Specifically, in our
model we assume that the charge is advected with the fluid and
implement this assumption by setting the effective conductivity
to zero in Ohm's law.}
For a relativistic stability study, the family of equilibria obtained here
for $q=q_0$ and $\tilde{l}={\rm const}$ allows one to start from the
neutral torus, $q_0=0$, with $l={\rm const}$ and examine how stability
changes as $q_0$ varies from one configuration to another.

Finally, the same canonical prescription allows us to explore how
the magnetic field geometry affects the location of the maxima of the
enthalpy potential. Preliminary numerical calculations for dipolar
fields indicate that, for constant specific charge and constant
canonical specific angular momentum, such maxima may occur away from
the equatorial plane. Levitating equilibrium tori have previously
been found in dipolar magnetic fields for constant kinematic specific
angular momentum and a spatially varying specific charge
profile~\cite{Kov-etal:2016:PRD:}. In subsequent work, we will use the
canonical representation to determine analytically under what conditions
closed zero-pressure surfaces surround the off-equatorial maxima and
to study the properties of the resulting tori.
\begin{acknowledgments}
The authors JK, PS, and CC acknowledge the institutional support of the Research Centre for Theoretical Physics and Astrophysics, Institute of Physics, Silesian University in Opava. The work was also supported by the internal grant SGS/24/2024 of the Silesian University in Opava. VK acknowledges the support of the Astronomical Institute of the Czech Academy of Sciences. 
\end{acknowledgments}
\vspace{1.0\baselineskip}
\appendix*
\section{Rearrangement of $\mathbb{R}_\mu$ in the canonical representation}
\label{Appendix}
Here we provide the algebraic steps
leading to Eq.~(\ref{Rcanonical}).
We start from the definitions of the
enthalpy-normalized canonical momenta
given in Eq.~(\ref{can}),
\begin{equation}
    \Pi_t=U_t+\frac{q}{{\mathrm e}^w}\mathcal A_t,\quad 
    \Pi_\phi = U_\phi+ \frac{q}{{\mathrm e}^w}\mathcal A_\phi, 
\end{equation}
and differentiate both expressions with respect to
$x^\mu$, where $\mu=r,\theta$. For $\alpha=t,\phi$,
using $\partial_\mu({\mathrm e}^{-w})=-{\mathrm e}^{-w}\partial_\mu w$,
we obtain
\begin{equation}
    \partial_\mu\Pi_\alpha
    =
    \partial_\mu U_\alpha
    +\frac{q}{{\mathrm e}^w}
    \partial_\mu\mathcal A_\alpha
    +\frac{\mathcal A_\alpha}
    {{\mathrm e}^w}\partial_\mu q
    -\frac{q\mathcal A_\alpha}
    {{\mathrm e}^w}\partial_\mu w.
\label{AppcanonicalDerivative}
\end{equation}
Multiplying the azimuthal component of
Eq.~(\ref{AppcanonicalDerivative}) by $\Omega$
and adding it to the temporal component, we obtain
\begin{equation}
\begin{aligned}
    \partial_\mu\Pi_t
    +\Omega\partial_\mu\Pi_\phi
    ={}&
    \partial_\mu U_t
    +\Omega\partial_\mu U_\phi\\
    &+\frac{q}{{\mathrm e}^w}
    \left(
    \partial_\mu\mathcal A_t
    +\Omega\partial_\mu\mathcal A_\phi
    \right)\\
    &+\frac{\mathcal A}
    {{\mathrm e}^w}\partial_\mu q
    -\frac{q\mathcal A}
    {{\mathrm e}^w}\partial_\mu w,
\end{aligned}
\label{AppcanonicalCombination}
\end{equation}
where
$\mathcal A=\mathcal A_t+
\Omega\mathcal A_\phi$,
as defined in Eq.~(\ref{cancomb}).

Rearranging Eq.~(\ref{AppcanonicalCombination}),
we obtain
\begin{equation}
\begin{aligned}
    &-\partial_\mu U_t
    -\Omega\partial_\mu U_\phi
    -\frac{q}{{\mathrm e}^w}
    \left(
    \partial_\mu\mathcal A_t
    +\Omega\partial_\mu\mathcal A_\phi
    \right)\\
    &=
    -\partial_\mu\Pi_t
    -\Omega\partial_\mu\Pi_\phi-\frac{q\mathcal A}
    {{\mathrm e}^w}\partial_\mu w
    +\frac{\mathcal A}
    {{\mathrm e}^w}\partial_\mu q.
\end{aligned}
\label{AppcanonicalResult}
\end{equation}
The left-hand side of this equation is precisely
$\mathbb R_\mu$ as introduced in
Eq.~(\ref{Eulerwcr}).
We therefore recover
Eq.~(\ref{Rcanonical}).
Note that $\Omega$ enters only as a multiplicative
factor in Eq.~(\ref{AppcanonicalCombination}), so that
no derivatives of $\Omega$ arise in this rearrangement.
\bibliography{references}
\end{document}